\documentclass[a4paper,11pt]{article}
\usepackage{jinstpub} 
\usepackage{lineno}
\pdfoutput=1
\usepackage[utf8]{inputenc}
\usepackage{float}
\usepackage{lmodern}

\usepackage{newtxtext,newtxmath}
\usepackage{graphicx}
\usepackage{url}
\usepackage{hyperref}
\usepackage{color}
\usepackage{enumitem}
\usepackage{subcaption}
\usepackage[dvipsnames]{xcolor}
\hypersetup{allcolors=[rgb]{0.0 0.0 0.6},linkcolor=[rgb]{0.75 0.05 0.05}}
\usepackage{bm}
\usepackage{epsfig}

\usepackage{makecell}
\usepackage{slashed}
\usepackage{color}
\usepackage{accents}
\usepackage{url}
\usepackage[dvipsnames]{xcolor}
\usepackage{cancel}
\usepackage[normalem]{ulem} 
\usepackage[colorinlistoftodos]{todonotes}
\usepackage{multirow}
\usepackage{natbib}
\usepackage{dsfont}
\usepackage{bbold}
\usepackage{xspace}
\usepackage{siunitx}
\usepackage{placeins}

\DeclareSIUnit\sq{\ensuremath{\Box}} 

\newcommand{\um}{$\mu$m\xspace}

\newcommand{\exclude}[1]{}

\begin{document}

\author[a]{Christina Wang,}
\emailAdd{christiw@fnal.gov}
\author[b]{Alexander Albert,}
\author[a]{Cristi\'an Pe\~na,} 
\author[a]{Shuoxing Wu,}
\author[b]{Adolf Bornheim,} 

\author[c]{Jason Allmaras,}
\author[a]{Artur Apresyan,}
\author[b]{Soham Bhattacharya,}
\author[d]{David Cabrerizo Pastor,}
\author[e]{Arash Jofrehei,}
\author[c]{Emanuel Knehr,}
\author[d]{Boris Korzh,}
\author[a]{Sergey Los,}
\author[c]{Jamie Luskin,}
\author[b]{Lautaro Narv\'{a}ez,}
\author[c]{Sahil Patel,}
\author[b]{Guillermo Reales Guti\'errez,}
\author[d]{Manish Sahu,}
\author[e]{Anna Sfyrla,}
\author[c]{Matthew Shaw,}
\author[b]{Maria Spiropulu,}
\author[a,b]{Si Xie}
 
\affiliation[a]{Fermi National Accelerator Laboratory, Batavia, IL 60510, U.S.A.}
\affiliation[b]{California Institute of Technology, Pasadena, CA 91125, U.S.A.}
\affiliation[c]{NASA Jet Propulsion Laboratory, Pasadena, CA 91011, USA}
\affiliation[d]{Department of Applied Physics, University of Geneva, CH-1205 Geneva, Switzerland}
\affiliation[e]{Department of Nuclear and High Energy Physics, University of Geneva, CH-1205 Geneva, Switzerland}

\title{Geometry-Dependent High-Energy Particle Detection in Superconducting Microwire Arrays}


\abstract{
We present detailed studies of four 8-channel $1\times1$~mm$^{2}$ WSi superconducting microwire single photon detector (SMSPD) arrays exposed to a 120~GeV hadron beam at the CERN Super Proton Synchrotron H6 beamline. 
We follow up on our previous studies of the efficiency and response of SMSPDs fabricated on 3~nm and 4.7~nm WSi films by simultaneously characterizing the detection efficiency of SMSPDs with varying wire widths and thicknesses. 
The sensors under study include three SMSPD arrays fabricated from a 5~nm-thick WSi film with meandering microwires 0.41, 0.72, and 1~\um wide, and one array fabricated from a 10~nm-thick WSi film with 0.41~\um-wide microwires. 
The measurements are enabled by a silicon tracking telescope that provides 12.3~\um in-situ spatial resolution.
All 5~nm-thick sensors reach an efficiency plateau with SMSPD current, consistent with saturated internal detection efficiency, and the plateau efficiency increases as the wire width decreases.
The 10~nm-thick sensor reaches the highest efficiency without saturating, with the best-performing pixel achieving $24.4\pm0.6\%$ ($61.0\pm1.6\%$ microwire-fill-factor-normalized) at fewer than $10^{4}$ dark counts per second.
These observations may indicate that combining thicker films with narrower microwires is a promising route toward higher efficiency for particle detection.
These results inform the development of high-efficiency SMSPD charged particle tracking systems for future accelerator-based experiments such as the FCC-ee and Muon Collider.
}

\maketitle
{
  \hypersetup{linkcolor=black}
}


\section{Introduction}
\label{sec:intro}
Superconducting Nanowire Single Photon Detectors (SNSPDs) are a leading detector technology for single-photon detection with diverse applications in optical communications~\cite{Mao:18,PhysRevLett.124.070501}, quantum information science~\cite{PRXQuantum.1.020317,Takesue:15, Shibata:14, PhysRevA.90.043804,Najafi_2015,Weston:16,Mueller:24}, and astronomy~\cite{ 10.1117/1.JATIS.7.1.011004}.
Despite their numerous advantages in ultra-low energy threshold (0.04~eV)~\cite{Taylor:23}, dark count rate ($\le10^{-5}$~Hz)~\cite{7752769,Shibata:14, Chiles:2021gxk}, and time resolution (few ps)~\cite{Korzh:2020, Mueller:24}, the exploration of the use of these detectors in high energy physics (HEP) experiments has only recently started, enabled by advances in the fabrication of large area superconducting films with micrometer-width superconducting wires~\cite{10.1063/5.0150282, 10.1063/5.0044057, 10.1117/1.JATIS.7.1.011004,Wang_2025, Korneeva2018, micron1, ChilesSMSPD2020,Charaev2020, Lita2021, XSMSPD, NbNMicrostrip, Protte2022}.
Such micrometer-width SNSPDs are referred to as superconducting microwire single-photon detectors (SMSPDs).

Our team has performed detailed detection efficiency measurements using proton, electron, and pion beams at the Fermilab Test Beam Facility (FTBF)~\cite{Pena:2024etu} and at the CERN Super Proton Synchrotron (SPS) H6 beam line facility~\cite{2025_Testbeam}. 
Previous studies used SMSPDs fabricated from 3--4.7~nm-thick WSi films.
These devices achieved detection efficiencies of 18.8\% and 24\%, respectively, and time
resolutions as low as 130~ps. 
Normalized to the fill factor (the fraction of the active area
covered by the microwire), these efficiencies correspond to 75\% and 60\%. 
We refer to this quantity as the fill-factor-normalized efficiency (also called the
microwire-fill-factor-normalized efficiency) throughout this work.

\begin{figure}[ht!]
	\centering
	\includegraphics[width=0.55\linewidth]{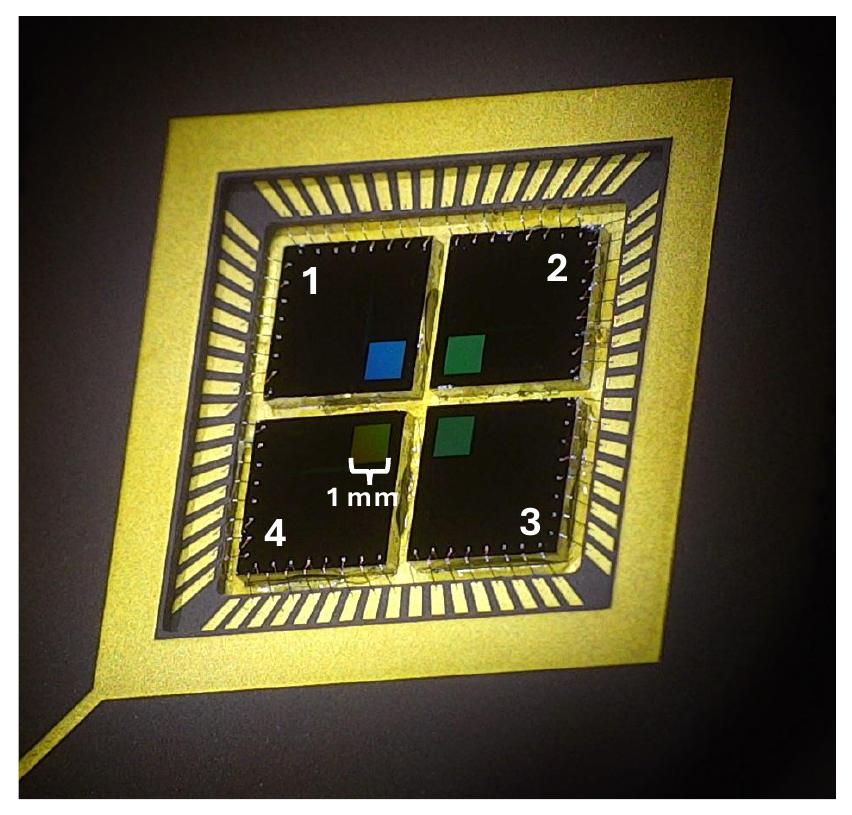}
    \includegraphics[width=0.8\linewidth]{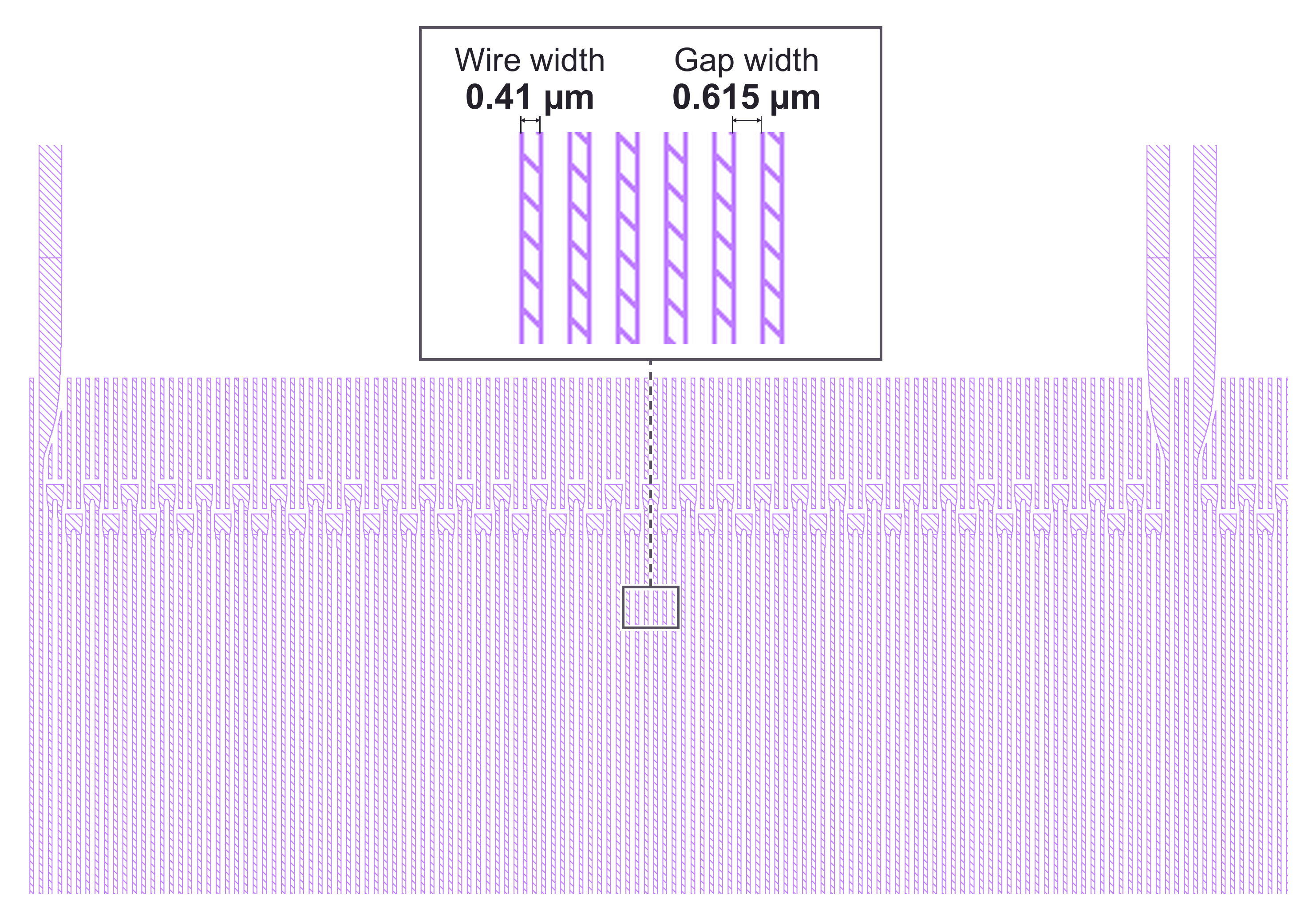}
 	\caption{The four characterized SMSPDs mounted to the same chip carrier (top) and a schematic of the meander structure of a sensor with 0.41\um-wide wires (bottom). 
    The numerical labels on the sensors correspond to the ``Sensor Number'' column in Table~\ref{tab:SMSPDs}. 
    The sensors (green and blue squares) are positioned near the center of the chip carrier to fit within the beam spot.
    }
	\label{fig:ChipCarrier}
\end{figure}

In this work, we present the first detailed detection efficiency measurements of four SMSPDs tested simultaneously, with microwire widths from 0.41 to 1~\um and thicknesses of 5 and 10~nm. 
These sensors are mounted to the same chip carrier, positioned as close as possible to fit within the beam spot, as shown in Figure~\ref{fig:ChipCarrier}. 
For the 5~nm-thick sensors, we observe an efficiency plateau with bias current, consistent with saturated internal detection efficiency, with the plateau efficiency increasing as the wire width decreases.
At the same 0.41~\um wire width, the 10~nm-thick sensor reaches a higher efficiency but without saturation.
The highest efficiency, $24.4\pm0.6\%$ ($61.0\pm1.6\%$ after normalizing by the 40\% microwire fill factor), was measured in the sensor with 10~nm-thick, 0.41~\um-wide microwires at a dark count rate (DCR) below $10^{4}$~Hz.

\begin{table}[ht]
    \centering
    \setlength{\tabcolsep}{8pt}
    \renewcommand{\arraystretch}{1.2}

    \begin{tabular}{c|c|c|c}
        Sensor & Wire Thickness & Wire Width & Approximate Wire \\
        Number & (nm) & (\um) & Length (cm) \\
        \hline
        1 & 5  & 0.41 & 12.2 \\ \hline
        2 & 5  & 0.72 & 6.9  \\ \hline
        3 & 5  & 1.00 & 5.0  \\ \hline
        4 & 10 & 0.41 & 12.2 \\
    \end{tabular}
    \caption{Summary of the pixel geometries for the four characterized SMSPDs. 
    The sensor number corresponds to the label on Figure~\ref{fig:ChipCarrier}. 
    Each sensor is a $1\times1$~mm$^{2}$ 8-channel SMSPD array.
    The width and thickness of the meandering microwire are the only parameters that vary between the sensors. 
    The total wire length is estimated by multiplying the pixel area by the fill factor, and then dividing by the wire width.}
    \label{tab:SMSPDs}
\end{table}

The SMSPD arrays under test are described in Section~\ref{sec:snspd}.
Section~\ref{sec:setup} describes the experimental setup at the beam line. 
The results of the full characterization of the SMSPD array are presented in Section~\ref{sec:results}.
Finally, the summary is presented in Section~\ref{sec:summary}.

\section{Superconducting microwire single photon detector array}
\label{sec:snspd}
In this test beam campaign, we characterized four $1\times1$~mm$^{2}$ 8-channel SMSPD arrays simultaneously, fabricated from WSi films.
The four SMSPD arrays are manufactured with the exact same process, only the wire thickness and widths were varied.
The fabrication was performed at the Jet Propulsion Laboratory.
Each pixel has dimensions of $0.125$~mm by $1$~mm. 
The WSi films were co-sputtered from W and Si targets with a target W:Si ratio of 1:2 and deposited onto 600~\um-thick Si wafers capped by a 240~nm-thick thermal oxide.
The sheet resistances were measured to be 0.5~\si{k\ohm}/\si{\sq} and 0.24~\si{k\ohm}/\si{\sq} at room temperature for the 5~nm and 10~nm films respectively. 
The SMSPDs have a microwire fill factor of 40\%, meaning the active microwire occupies 40\% of the pixel area, and feature an additional gap of twice the microwire pitch between the adjacent pixels of the array.
The different wire width and thicknesses are summarized in Table~\ref{tab:SMSPDs}.
After etching, the microwires were covered with a 3~nm-thick blanket of amorphous silicon. 
An additional 9~nm-thick cap was added to cover the entire wafer for passivation.
More details on the optical lithography of SMSPD can be found in Ref.~\cite{6994823}.
In this work, each pixel has an individual single-ended readout.
A schematic of the meander structure of the sensor is shown in Figure~\ref{fig:ChipCarrier} (bottom).

\begin{figure}[ht]
	\centering
	\includegraphics[width=0.55\linewidth]{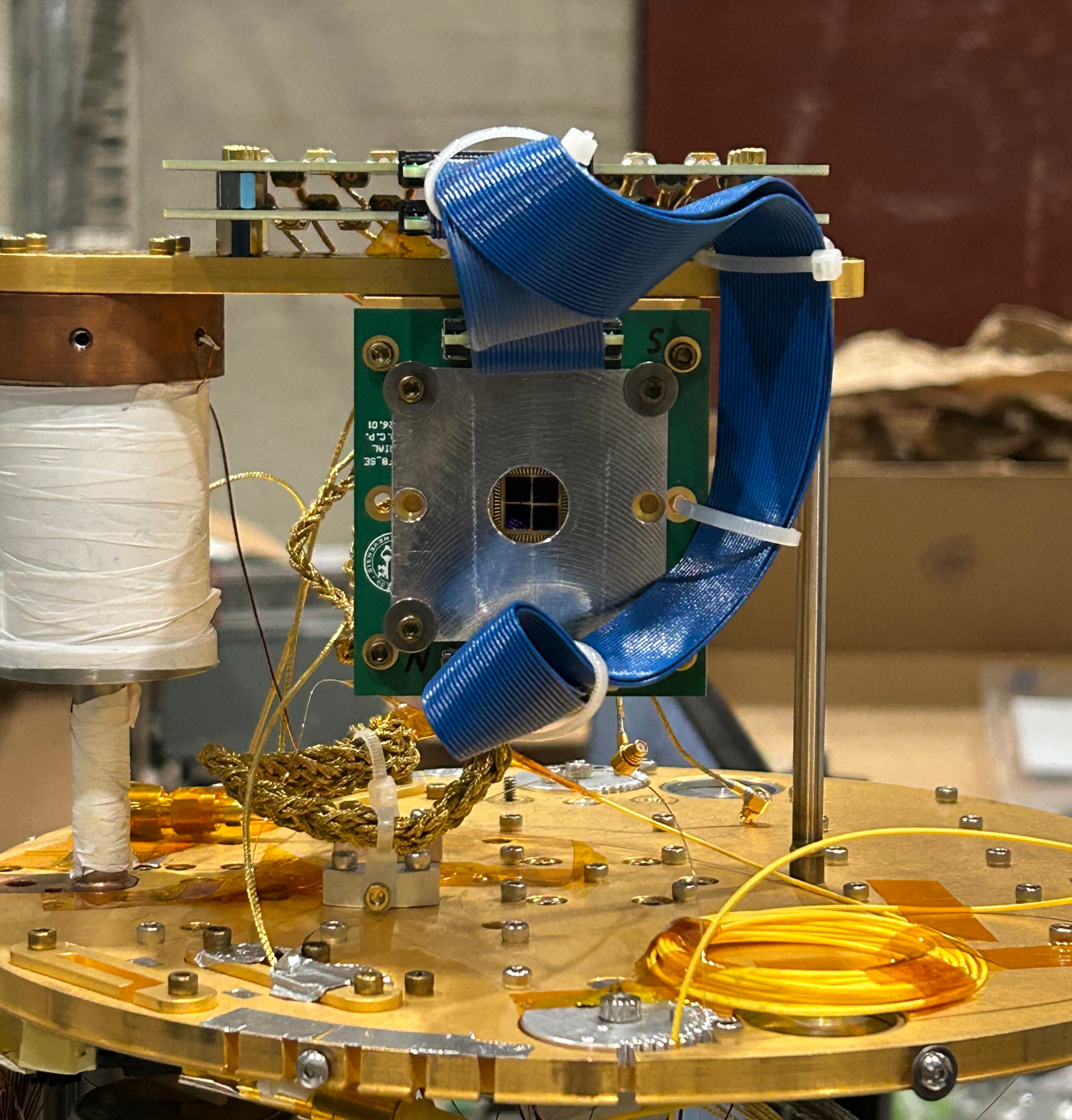}
 	\caption{A photograph of the SMSPD under study attached to the cold plate in the cryostat.}
	\label{fig:Mounting}
\end{figure}

The SMSPD is cooled down to 0.8~K with a PhotonSpot Helium-4 sorption fridge that has a hold time of about 30 hours.
The SMSPD was mounted vertically on a copper L-bracket from the base plate.
It was mechanically and thermally coupled to have normal incidence with respect to the beam, as shown in Figure~\ref{fig:Mounting}.

In this test beam campaign, we biased, amplified, and read out 12 pixels independently: 2 for the sensor with 5~nm thick, 0.41~\um-wide wires; 3 for the sensor with 5~nm thick, 0.72~\um-wide wires; 4 for the sensor with 5~nm thick, 1~\um-wide wires; and 3 for the sensor with 10~nm thick, 0.41~\um-wide wires. 
Each pixel that is read out is connected to a two-stage cryogenic DC-coupled amplifier operating at 40~K. 
These amplifiers were developed by our group to provide a total gain of 30~dB for signal in the 10~MHz to 1~GHz frequency range, similar to that used in Ref.~\cite{Pena:2024etu,10.1063/5.0150282, 2025_Testbeam}.
The first stage of the amplifier is based on a low noise high-electron-mobility transistor and the second stage is based on a silicon germanium amplifier.
The DC-coupled amplifier also simultaneously provides SMSPD biasing through the same signal cable.
The signal from each SMSPD pixel is connected through RF cables to room temperature.
Subsequently, the RF signals are recorded as a waveform by an oscilloscope, described in more detail in Section~\ref{sec:setup}. 

Since the bias current of the SMSPD is provided through the DC-coupled amplifier, it depends not only on the bias voltage provided, but also on the DC offset of the amplifier and the parasitic resistance of the SMSPD, both of which might vary between different cool-down cycles.
Therefore, the current–voltage characteristic (IV curve) of the SMSPD pixels was measured at the beginning of every cool-down cycle to derive the DC offset of the cryogenic amplifier and the parasitic resistance of the SMSPD and their variations.
Variations in the parasitic resistance of the SMSPD and the DC offset of the cryogenic amplifier over different cool-down cycles result in a systematic uncertainty on the SMSPD current that ranges from 0.1--1.5~$\mu$A.

\section{The experimental setup at the CERN SPS H6 beam line}
\label{sec:setup}

The data presented in this paper were collected at the CERN SPS H6 beam line, which provides secondary particle beams produced by the interaction of the primary proton beam with a momentum of 400~GeV from the SPS on a thin beryllium plate primary target.
The secondary particle beams are composed mainly of charged pions and protons, with a few percent of positrons and kaons~\cite{Atherton:133786}.
The primary proton beams are slowly extracted from the SPS towards the primary target, delivering about one to three 4.8~s-long spills every 40 seconds.
The number of spills depends on the number of facilities and users that require SPS extraction at the time.
In this paper, we will report on the results of the SMSPD response to a 120~GeV hadron beam, mainly composed of pions and protons.
The H6 beam line is equipped with a beam telescope to measure the position of each incident particle precisely.
The telescope consists of six sensor planes using MIMOSA 26 monolithic active pixel devices with 18.4~\um pitch~\cite{Jansen:2016bkd}, five of which were in use during our test beam campaign.
Since each SMSPD pixel is only 125~\um wide, it is important to optimize the spatial resolution of the telescope to be able to give an accurate measurement of the detection efficiency of the SMSPD.
To optimize the position resolution measurement from the telescope, the SMSPD is placed in between the telescope with three sensors upstream and two sensors downstream, where the modules are placed as close to the cryostat as possible. 
During this data-taking period, the spatial resolution of the telescope just after the cryostat was measured to be 12.3~\um$\pm$ 0.1~\um.
The spatial resolution of the telescope was characterized by studying the shape of the efficiency turn-on curve at the straight edge of a Low Gain Avalanche Detector (LGAD) that is placed immediately downstream of the cryostat.
Since the edge of the active area of the LGAD is much sharper than the 1--2~\um scale~\cite{Heller_2022}, any turn-on effect is attributed to the tracker resolution and can be extracted by a fit to an error function. 
The same method averaged over the edges of the 4 SMSPDs resulted in a measured resolution of 14.5$\pm$0.5~\um. 

A Photek 240 micro-channel plate (MCP-PMT) detector operated at -4.2~kV is located downstream of the telescope and the SMSPD, and provides a precise reference timestamp with resolution below 10~ps~\cite{Ronzhin:2015idh}.

The SMSPD and MCP-PMT waveforms are acquired using two Lecroy WaveRunner 8208HD oscilloscopes. 
These oscilloscopes each feature eight readout channels with a bandwidth of 2~GHz and a sampling rate of 10~GS/s per channel. 

The trigger signal originates in an independent device, a customized $5\times5$~mm LYSO crystal coupled to a silicon photomultiplier (SiPM) to limit the triggered events to a small area around the SMSPD.
The signal from the SiPM is sent to one of the oscilloscope channels and used as a trigger.
The trigger output of this oscilloscope is then split and sent to the trigger logic unit of the tracking telescope and trigger of the second oscilloscope. 
The MCP-PMT output is split and read out by both oscilloscopes to provide a shared time reference between the two scopes.

\begin{figure}[h!]
	\centering
	\includegraphics[width=0.95\linewidth]{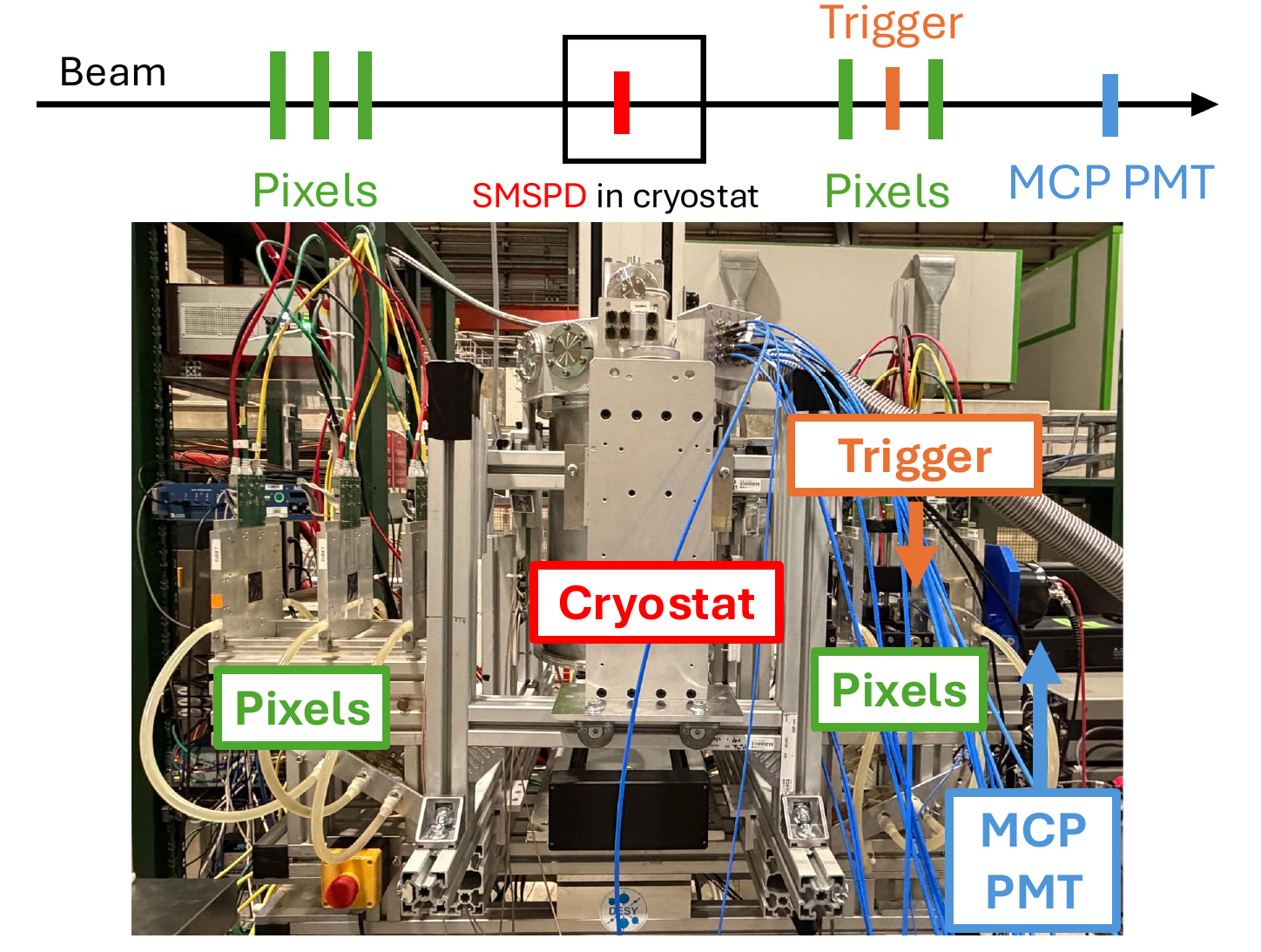}
 	\caption{
  A schematic diagram (top) and photograph (bottom) of the SMSPDs under study and the reference instruments along the beam line.
}
	\label{fig:FTBFSetup}
 
\end{figure}

Events are built by merging the telescope and oscilloscope data offline matching trigger counters from each system.
The telescope data are reconstructed with the Corryvreckan software~\cite{Dannheim:2020jlk}.
A schematic of the experimental setup is shown on the top of Figure~\ref{fig:FTBFSetup}, which represents the arrangement of the cryostat hosting the SMSPD with respect to the telescope tracker, trigger, and MCP-PMT. 
The bottom of Figure~\ref{fig:FTBFSetup} shows a photograph of the setup.

\section{Experimental results}
\label{sec:results}

In this section, we present detailed study of the SMSPDs response to 120~GeV hadrons, including results on the sensor signal properties, and detection efficiency. 

Events considered in our analysis are required to have a high-quality track with a measured hit position inside the SMSPD active area.
A high-quality hadron track must have hits in all 5 MIMOSA planes and a reduced $\chi^2$ less than 10 from the track fit.
In addition, to identify tracks unambiguously, we require there to be exactly one reconstructed track per event.
To ensure a reliable reference for particle time, the event must also have an MCP-PMT signal consistent with a minimum ionizing particle (MIP).

\begin{table}[h!]
\centering
\small
\begin{tabular}{ccc|rr}
\hline
Wire Thickness & Wire Width & Pixel Number & SMSPD Current & DCR \\
(nm) & (\um) & & ($\mu$A) & (Hz) \\
\hline
5  & 0.41 & 3 & $10.1 \pm 1.4$ & $902 \pm 30$   \\
5  & 0.41 & 4 & $11.2 \pm 1.4$ & $2708 \pm 52$  \\
\hline
5  & 0.72 & 1 & $29.4 \pm 1.5$ & $931 \pm 31$   \\
5  & 0.72 & 2 & $27.0 \pm 1.5$ & $678 \pm 26$   \\
5  & 0.72 & 4 & $28.1 \pm 1.5$ & $672 \pm 26$   \\
\hline
5  & 1.00 & 1 & $41.5 \pm 0.9$ & $323 \pm 18$   \\
5  & 1.00 & 5 & $42.5 \pm 1.5$ & $363 \pm 19$   \\
5  & 1.00 & 6 & $43.9 \pm 0.7$ & $526 \pm 23$   \\
5  & 1.00 & 8 & $48.4 \pm 1.1$ & $1194 \pm 35$  \\
\hline
10 & 0.41 & 2 & $34.7 \pm 0.3$ & $5072 \pm 71$  \\
10 & 0.41 & 3 & $34.8 \pm 0.3$ & $5003 \pm 71$  \\
10 & 0.41 & 5 & $34.8 \pm 0.5$ & $3681 \pm 61$  \\
\hline
\end{tabular}
\caption{The SMSPD current and associated DCR at the main bias
point used for measuring the average pulses, amplitude distribution, and efficiency of the 12 pixels. The uncertainties on the bias current are derived from the variations of the current offset and parasitic resistance across cooldowns. The uncertainties on the DCR are Poisson statistical uncertainties. }
\label{tab:SMSPDCurrents}
\end{table}

\subsection{Signal response}

\begin{figure}[h!]
    \centering

    \begin{subfigure}[h]{0.49\textwidth}
        \centering
        \includegraphics[width=\textwidth]{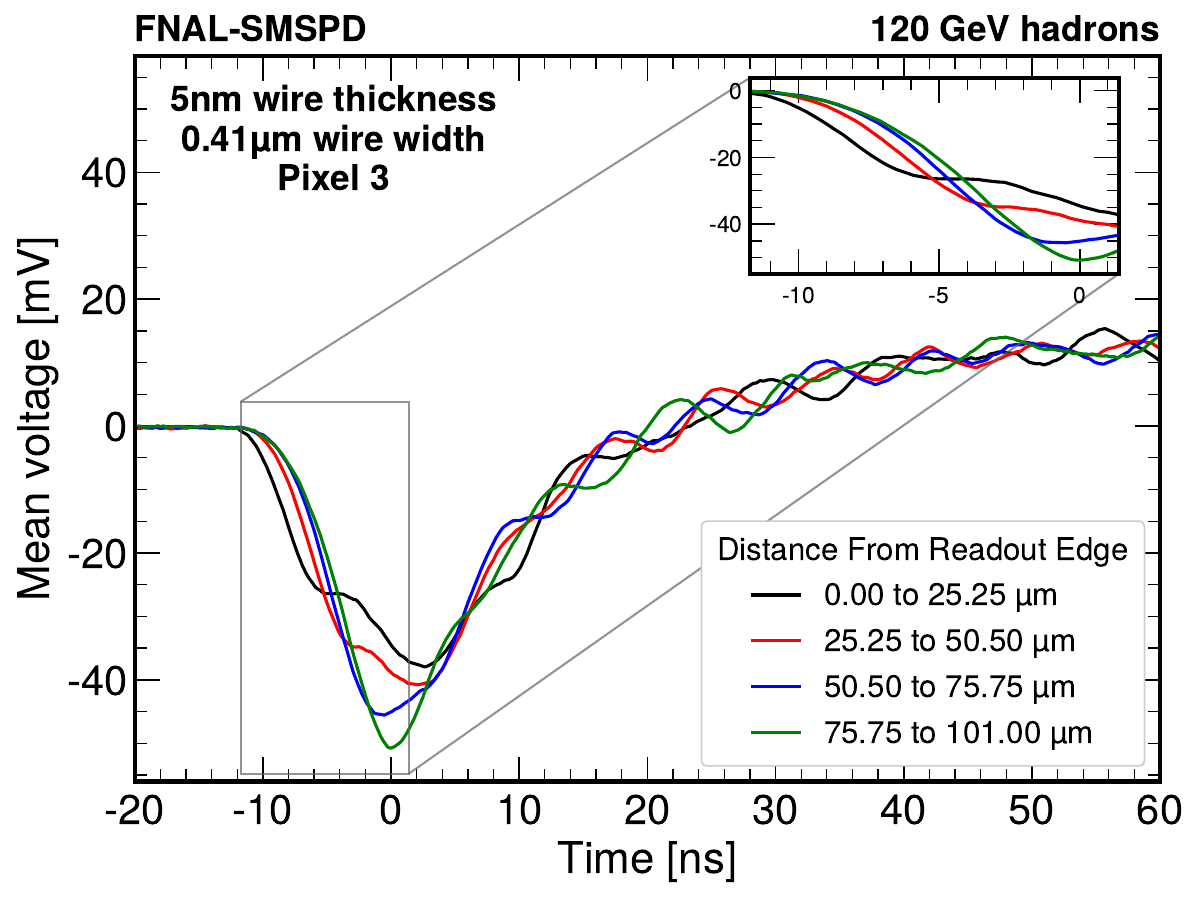}
        \label{fig:averagePulses5nm0.41um}
    \end{subfigure}
    \begin{subfigure}[h]{0.49\textwidth}
        \centering
        \includegraphics[width=\textwidth]{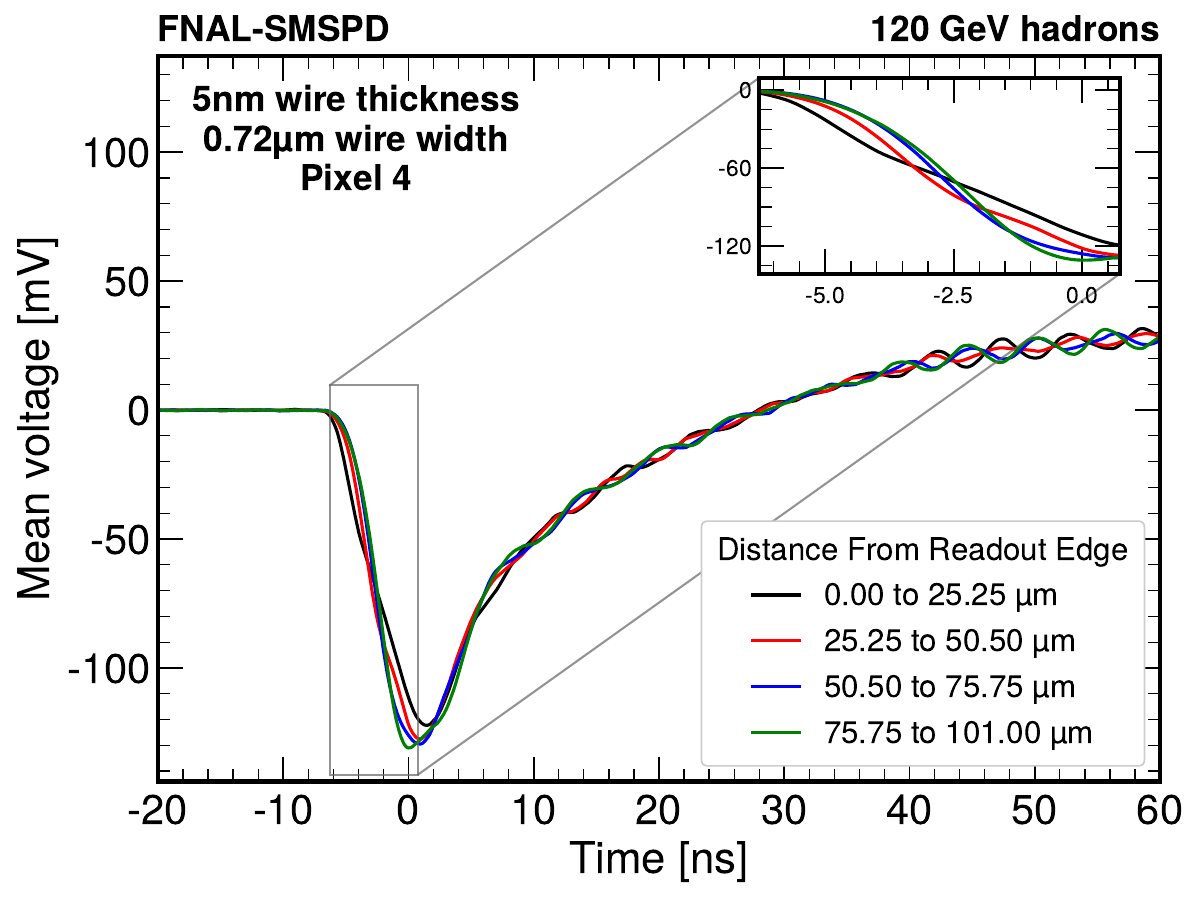}
        \label{fig:averagePulses5nm0.72um}
    \end{subfigure}


    \begin{subfigure}[h]{0.49\textwidth}
        \centering
        \includegraphics[width=\textwidth]{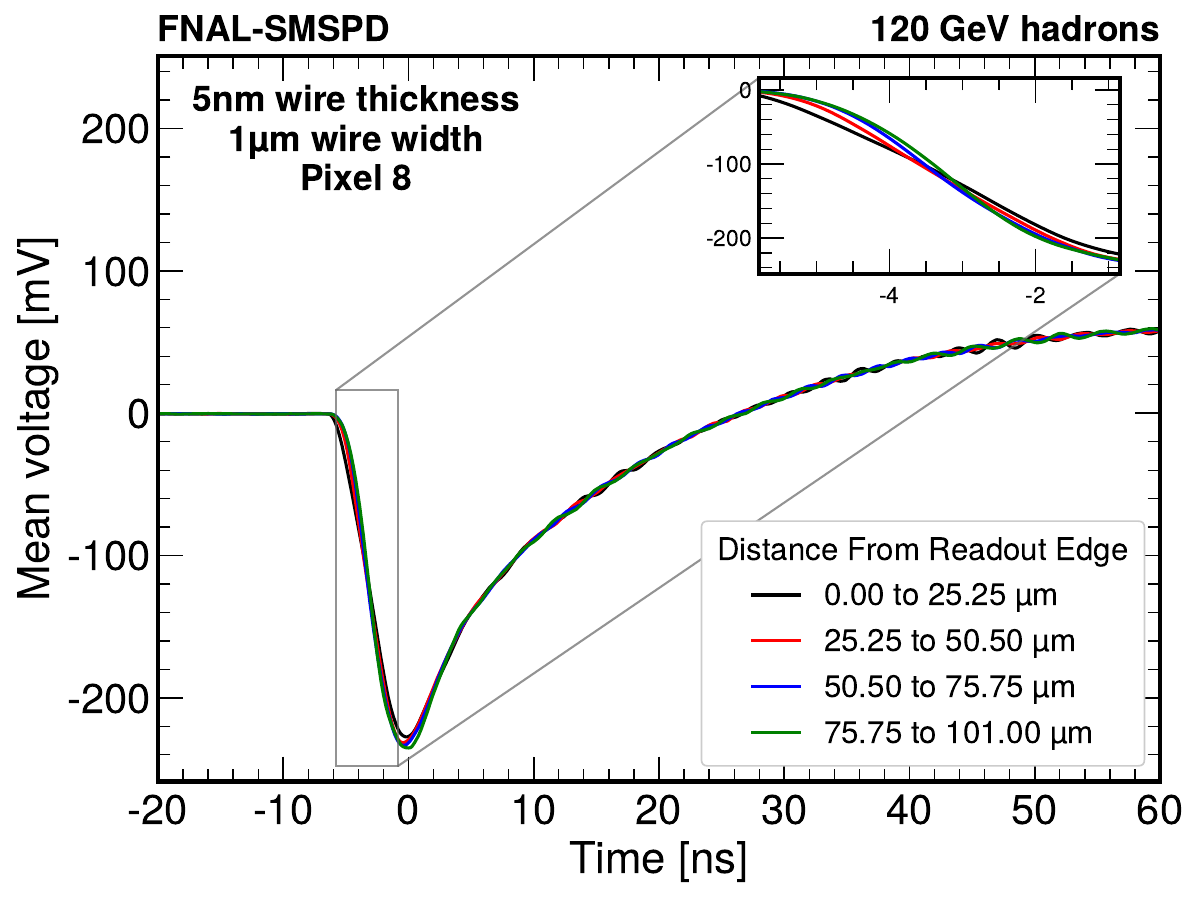}
        \label{fig:averagePulses5nm1um}
    \end{subfigure}
    \begin{subfigure}[h]{0.49\textwidth}
        \centering
        \includegraphics[width=\textwidth]{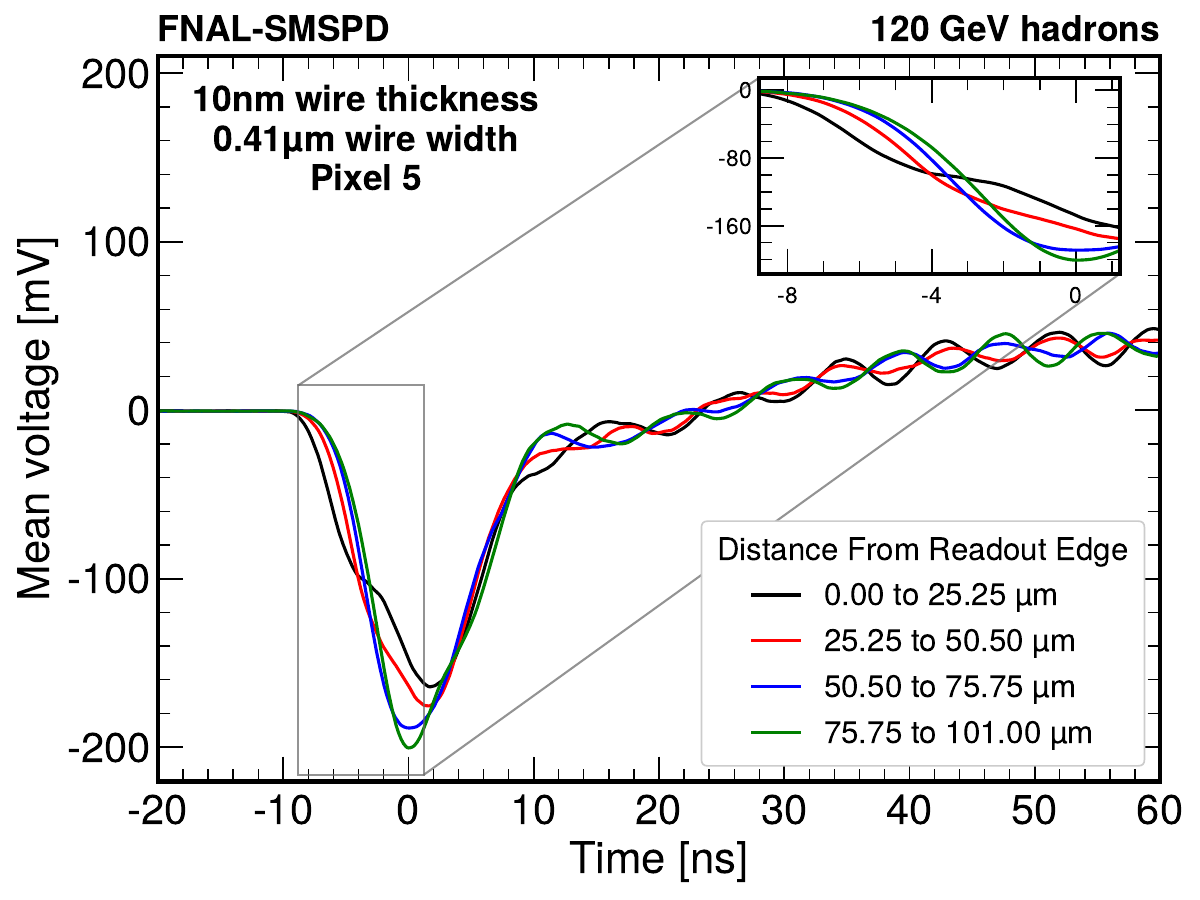}
        \label{fig:averagePulses10nm0.41um}
    \end{subfigure}

    \caption{The average pulse shapes from a selected pixel of each of the four SMSPDs, with wire widths of 0.41~\um (top left), 0.72~\um (top right), and 1~\um (bottom left) for the 5~nm-thick sensors, and 0.41~\um (bottom right) for the 10~nm-thick sensor. 
    All averaged pulses for a given pixel are shifted by a common offset so that the peak of the largest waveform is at 0~ns.
    The bias currents supplied to each pixel are presented in Table~\ref{tab:SMSPDCurrents}. 
    Selected waveforms have a reconstructed hadron track position within the defined short axis slice and an amplitude that is well above the pixel's readout noise.  
    The inset of each plot shows the leading edge of the averaged waveforms, demonstrating a measurable delay and variation in pulse shape for events that are further from the readout end of the microwire.}
    \label{fig:averagepulses}
\end{figure}

We first present results on the signal properties and response of our SMSPDs. 
Table~\ref{tab:SMSPDCurrents} lists the default bias current and the associated DCR for each SMSPD pixel.
Averaged waveforms for triggered events produced by the SMSPD pixels are shown in Figure~\ref{fig:averagepulses}. 
We observed pulse-level features vary by sensor and with the longitudinal position of the hotspot induced by the incident hadron.
The individual meanders within each sensor are narrower than the resolution of the tracking telescope, so we cannot reconstruct the exact longitudinal position of each hit. 
We therefore use the track position along the pixel's short (0.125~mm) side, which is perpendicular to the meanders, as a proxy for the distance between the hadron impact point and the readout end of the wire.
We bin events within each pixel's fiducial area by the reconstructed track's distance from the readout edge along the short side of pixels, excluding events within 12~\um of any sensor edge.

As shown in Figure~\ref{fig:averagepulses}, pulses from hadrons incident near the grounded end of the wire arrive up to $\sim$1~ns later than those from hadrons incident near the readout end, depending on the wire length. 
This longitudinal delay is enhanced in the sensors with narrower, and therefore longer microwires (top left and bottom right of Figure~\ref{fig:averagepulses}), as expected. 
In these same narrower and longer sensors, we also observe a distorted leading edge and a reduced amplitude when the hadron is incident near the readout end of the wire. 
These features are also observed and modeled in~\cite{Marvinney_2021}, attributing these distortions to the interference of the original pulse with its electrical reflection off the grounded end of the wire due to the impedance mismatch at the ground end. 
The effect is most visible for hadrons incident near the readout end, where the reflection traverses nearly the entire length of the microwire to the grounded end and back, arriving with a delay comparable to the pulse rise time, $\mathcal{O}$(1~ns), before interfering with the original pulse.

\begin{figure}[htbp!]
    \centering

    \begin{subfigure}[h]{0.49\textwidth}
        \centering
        \includegraphics[width=\textwidth]{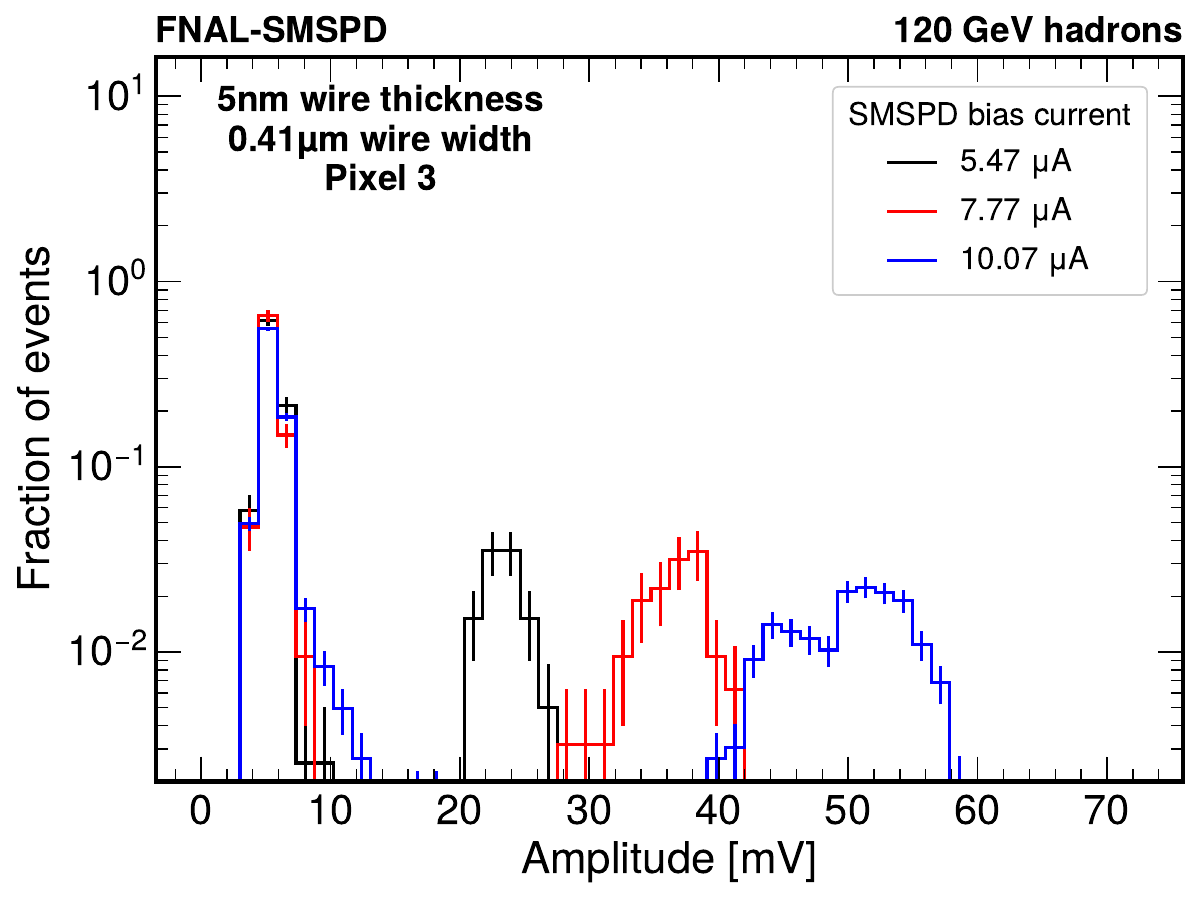}
        \label{fig:subplot1}
    \end{subfigure}
    \hfill
    \begin{subfigure}[h]{0.49\textwidth}
        \centering
        \includegraphics[width=\textwidth]{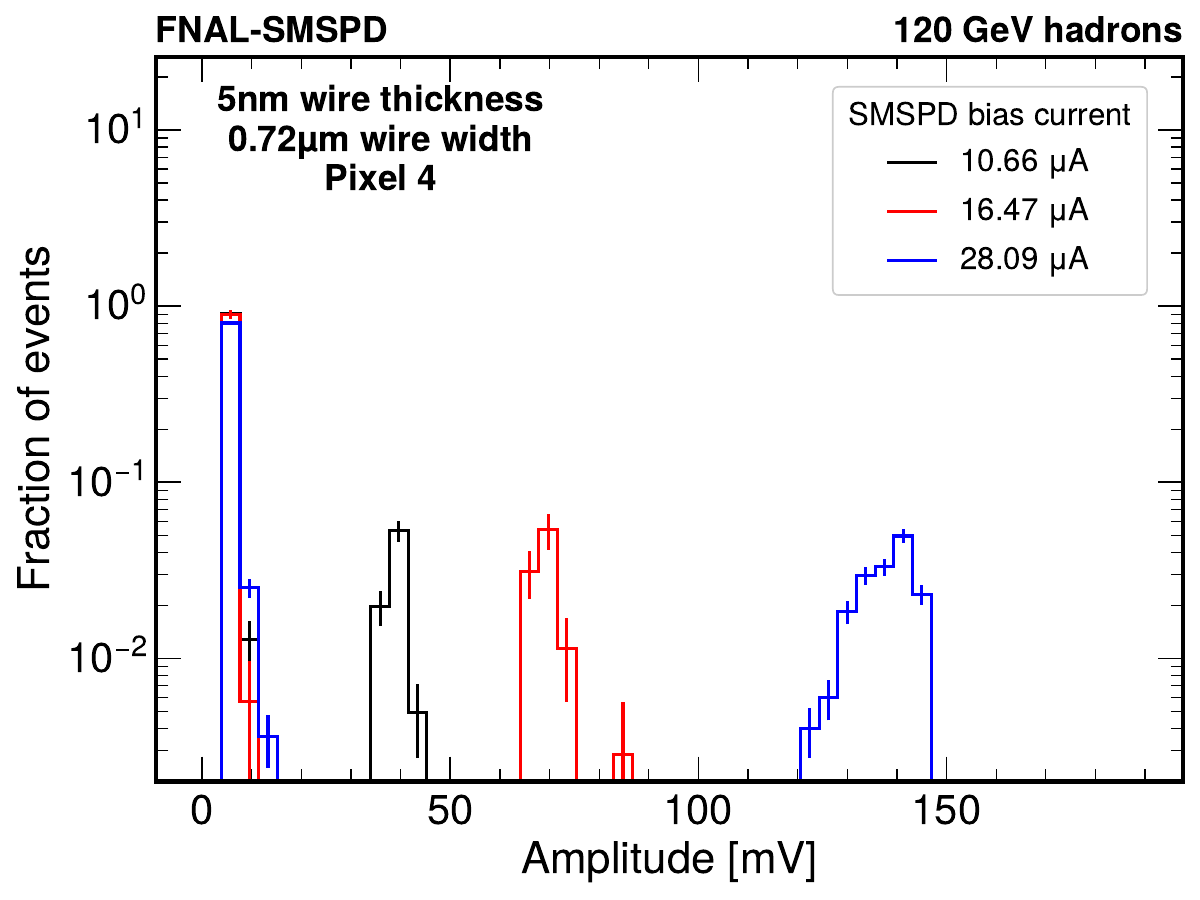}
        \label{fig:subplot2}
    \end{subfigure}


    \begin{subfigure}[h]{0.49\textwidth}
        \centering
        \includegraphics[width=\textwidth]{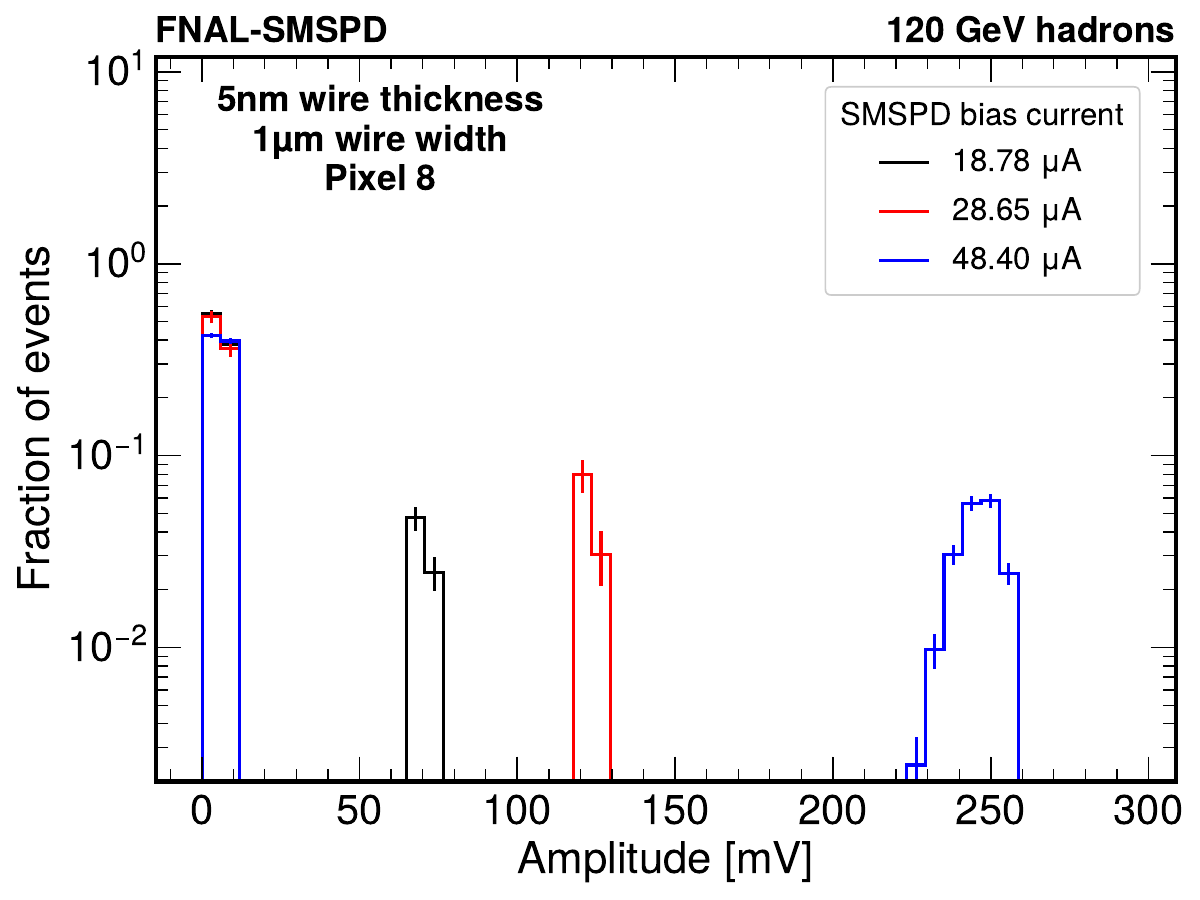}
        \label{fig:subplot3}
    \end{subfigure}
    \hfill
    \begin{subfigure}[h]{0.49\textwidth}
        \centering
        \includegraphics[width=\textwidth]{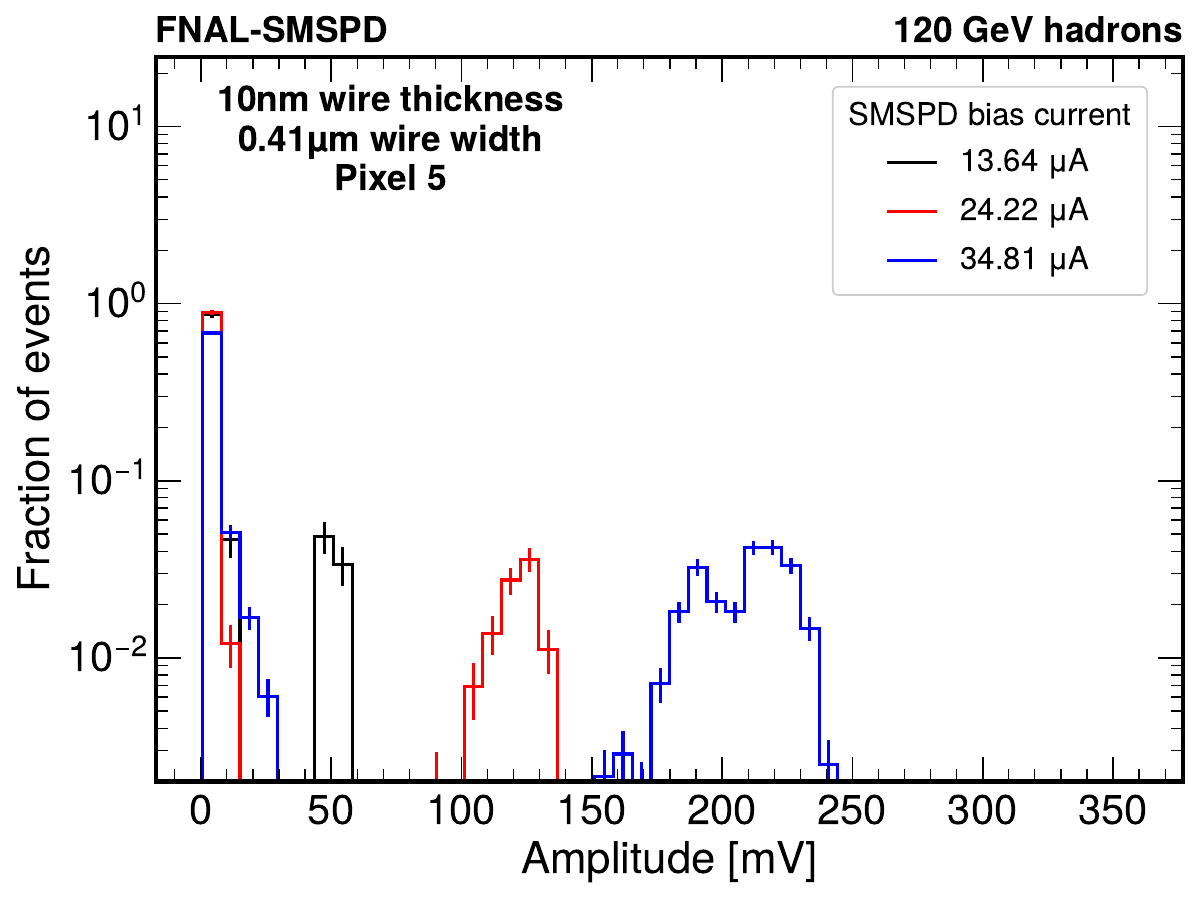}
        \label{fig:subplot4}
    \end{subfigure}

    \caption{The reconstructed amplitude distributions of one pixel per sensor (pixel 3 of the 5~nm-thick, 0.41~\um-wide wire sensor in the top left, pixel 4 of the 5~nm-thick, 0.72~\um-wide wires in the top right, pixel 8 of the 5~nm-thick, 1~\um-wide wires in the bottom left, and pixel 5 of the 10~nm-thick, 0.41~\um-wide wires in the bottom right) at various bias currents are shown. 
    The first peak from the left are produced by electronic baseline noise and the subsequent peaks are produced by particle detection signal pulses. 
    The mean of the signal amplitude increases linearly with the bias current as expected. 
    The bimodal shape of the signal peak in the sensors with narrower and longer microwires (top left and bottom right) at the larger biases is consistent with the waveform-shape differences observed in the average pulse distributions in Figure~\ref{fig:averagepulses}.} 
    \label{fig:amplitudeDistributions}
\end{figure}

We measure the distribution of waveform amplitudes for triggered events in which the hadron is incident within the fiducial area of the plotted pixel. 
The reconstructed amplitude of the waveforms increases linearly as the bias current increases, as shown in Figure~\ref{fig:amplitudeDistributions}. 
In order to efficiently select signal events for our efficiency measurements for each bias, we select an amplitude cut that is well above the readout noise but below the corresponding high amplitude peak.

\begin{figure}[htbp]
    \centering

    \begin{subfigure}[h]{0.49\textwidth}
        \centering
        \includegraphics[width=\textwidth]{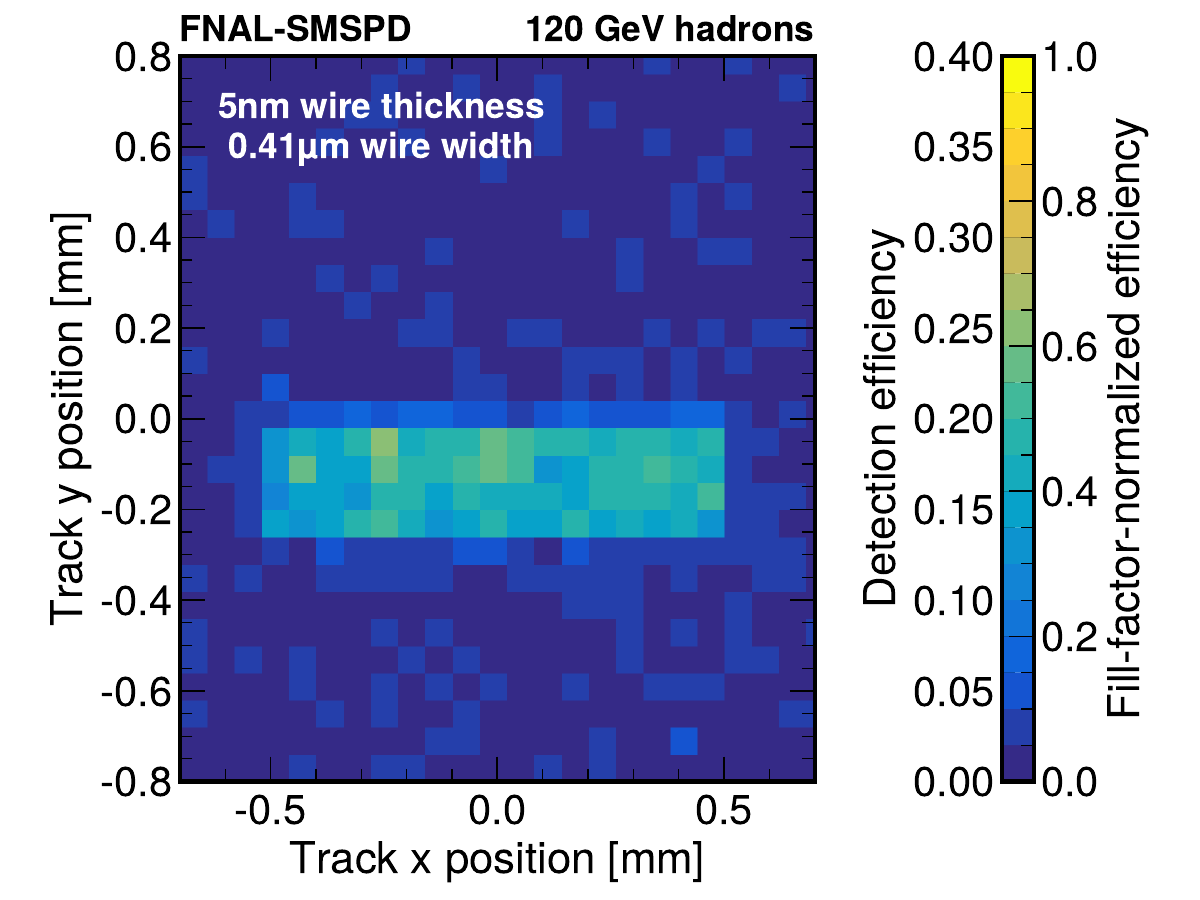}
        \label{fig:biasScan5nm0.41um}
    \end{subfigure}
    \hfill
    \begin{subfigure}[h]{0.49\textwidth}
        \centering
        \includegraphics[width=\textwidth]{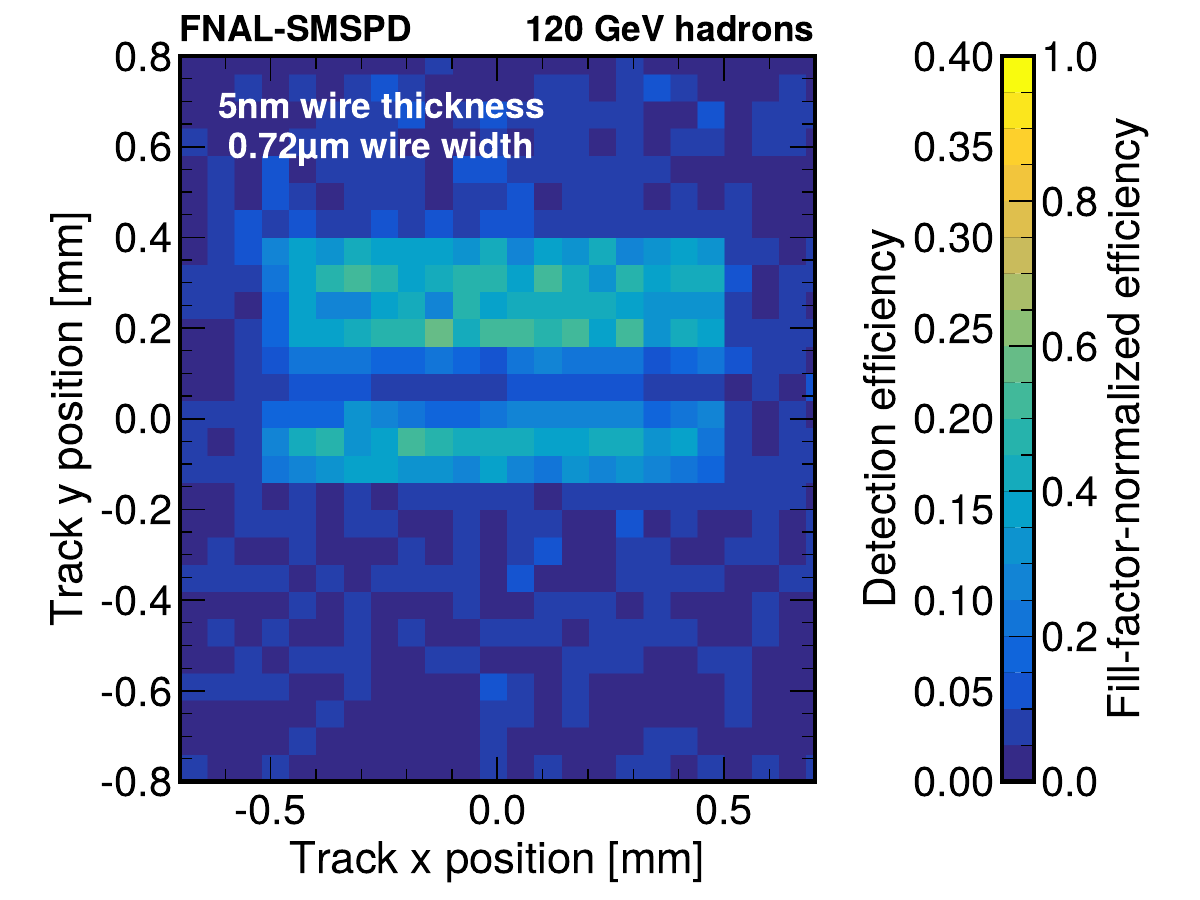}
        \label{fig:biasScan5nm0.72um}
    \end{subfigure}


    \begin{subfigure}[h]{0.49\textwidth}
        \centering
        \includegraphics[width=\textwidth]{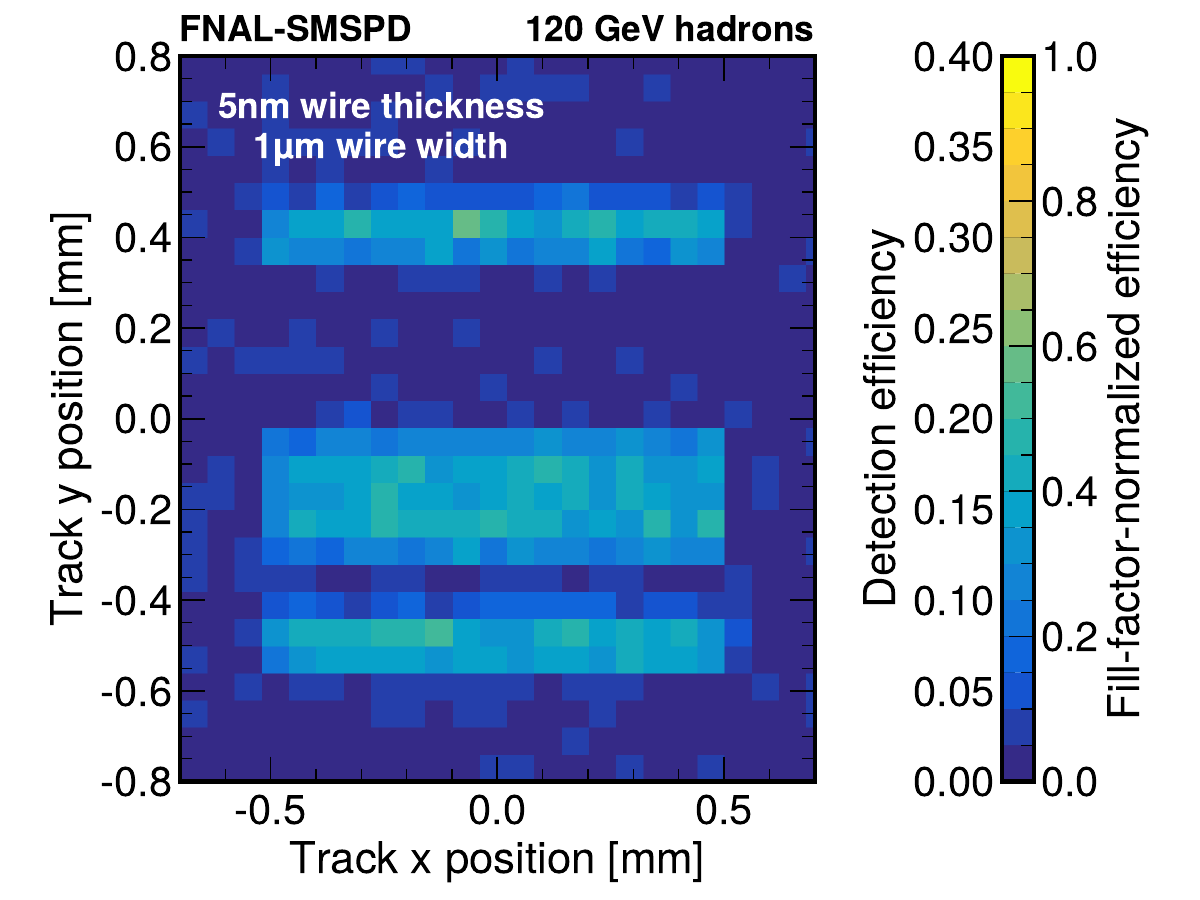}
        \label{fig:biasScan5nm1um}
    \end{subfigure}
    \hfill
    \begin{subfigure}[h]{0.49\textwidth}
        \centering
        \includegraphics[width=\textwidth]{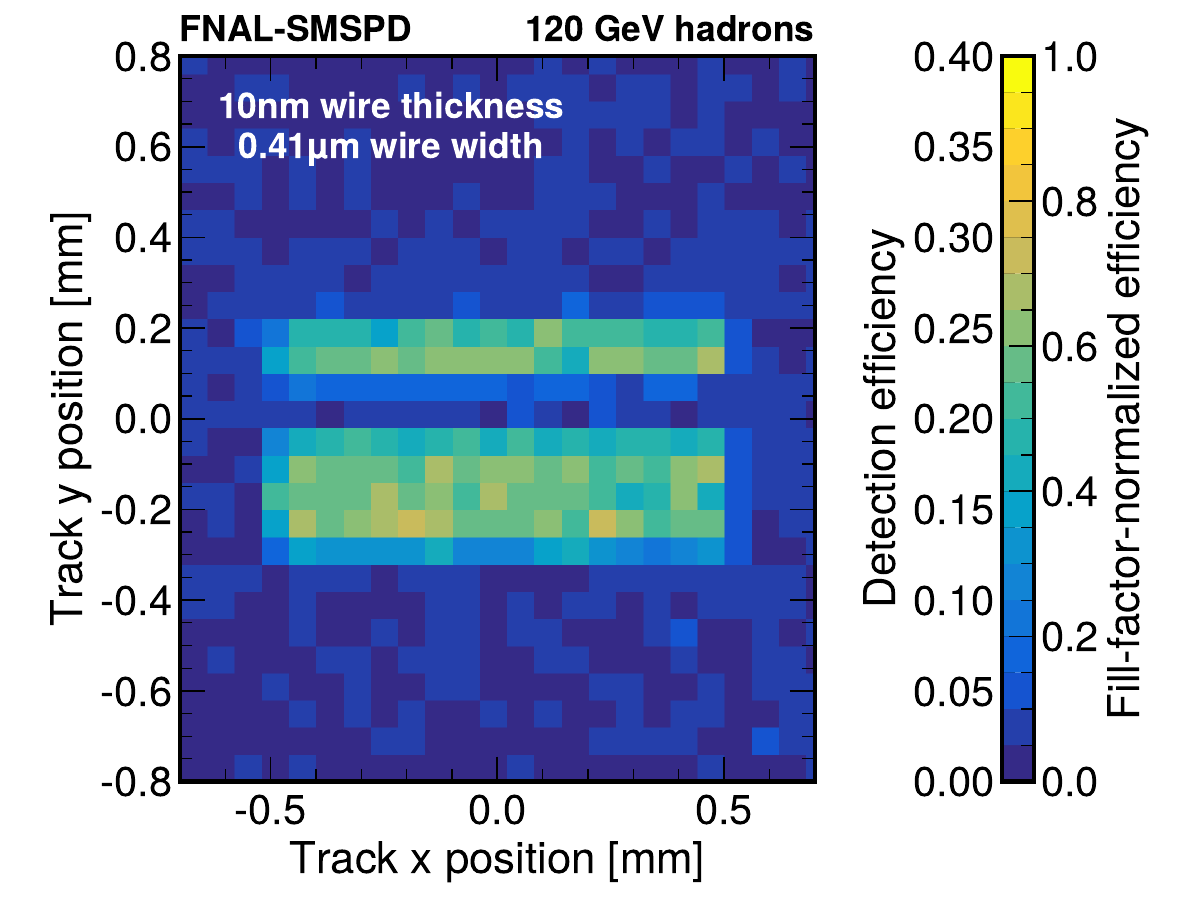}
        \label{fig:biasScan10nm0.72um}
    \end{subfigure}

    \caption{The (fill-factor-normalized) detection efficiencies of the four SMSPDs (top left: 5~nm-thick, 0.41~\um-wide wires; top right: 5~nm-thick, 0.72~\um-wide wires; bottom left: 5~nm-thick, 1~\um-wide wires; bottom right: 10~nm-thick, 0.41~\um-wide wires) are shown as a function of the x and y track positions of the incident hadrons. 
    The bias currents supplied to each pixel are presented in Table~\ref{tab:SMSPDCurrents}. 
    The track positions are rotated and translated so that the $x$-axis lies along the SMSPD long axis and the sensors are centered near the origin.
    We observed good uniformity across pixels from the same sensor.
    The gaps in between pixels are expected, corresponding to pixels that have not been readout. We observe the highest detection efficiency in the sensor with 10~nm-thick microwires. The three 5~nm-thick microwire sensors demonstrate comparable efficiencies at these particular biases with a similar DCR. A more comprehensive comparison across biases is shown in Figure~\ref{fig:biasScan}.
    }
    \label{fig:2DEfficiencyMaps}

\end{figure}

\subsection{Efficiency measurement}
In order to measure the device efficiency, events are required to have a well measured track in the telescope and a MIP-like response in the MCP-PMT.
The detection efficiency is measured as the fraction of these events that also have a signal above threshold in the measured SMSPD pixel that is in time with the MCP-PMT.
The timing window for each SMSPD pixel is determined from the distribution of $\Delta t = t_\mathrm{SMSPD} - t_\mathrm{MCP\text{-}PMT}$, where $t_\mathrm{SMSPD}$ and $t_\mathrm{MCP\text{-}PMT}$ are the time at which the signals cross a fixed 5~mV threshold for the SMSPD and MCP-PMT respectively.
The 5~mV threshold allows us to eliminate baseline noise while maintaining high efficiency for signals collected at the smallest bias settings. 
We fit the $\Delta t$ distribution with either a Gaussian or an exponentially modified Gaussian (EMG), and define the timing window as the interval containing 99\% of the fit area, with equal components to the left and the right of the fit maximum. The duration of this timing window ranges from 2.7--7.7~ns depending on the wire geometry.
The efficiency measurement is performed as a function of the reconstructed track position of the incident hadron. 

Figure~\ref{fig:2DEfficiencyMaps} shows the (fill-factor-normalized) detection efficiency as a function of the particle track x and y positions for each sensor.
The fill-factor-normalized efficiency is the efficiency assuming particles passing through the dielectric gaps between the wires do not produce a detectable signal and it is calculated as the raw detection efficiency divided by 0.4.
For these efficiency maps, we select a bias for each pixel that maintains DCR below $10^4$~Hz. 
This range of DCR ensures that the percentage of the acquisition time where a dark count pulse would be expected is $<$1\%, as the pulse width is significantly less than 1$\mu$s. 

\begin{figure}[ht]
	\centering
 	\includegraphics[width=0.6\linewidth]{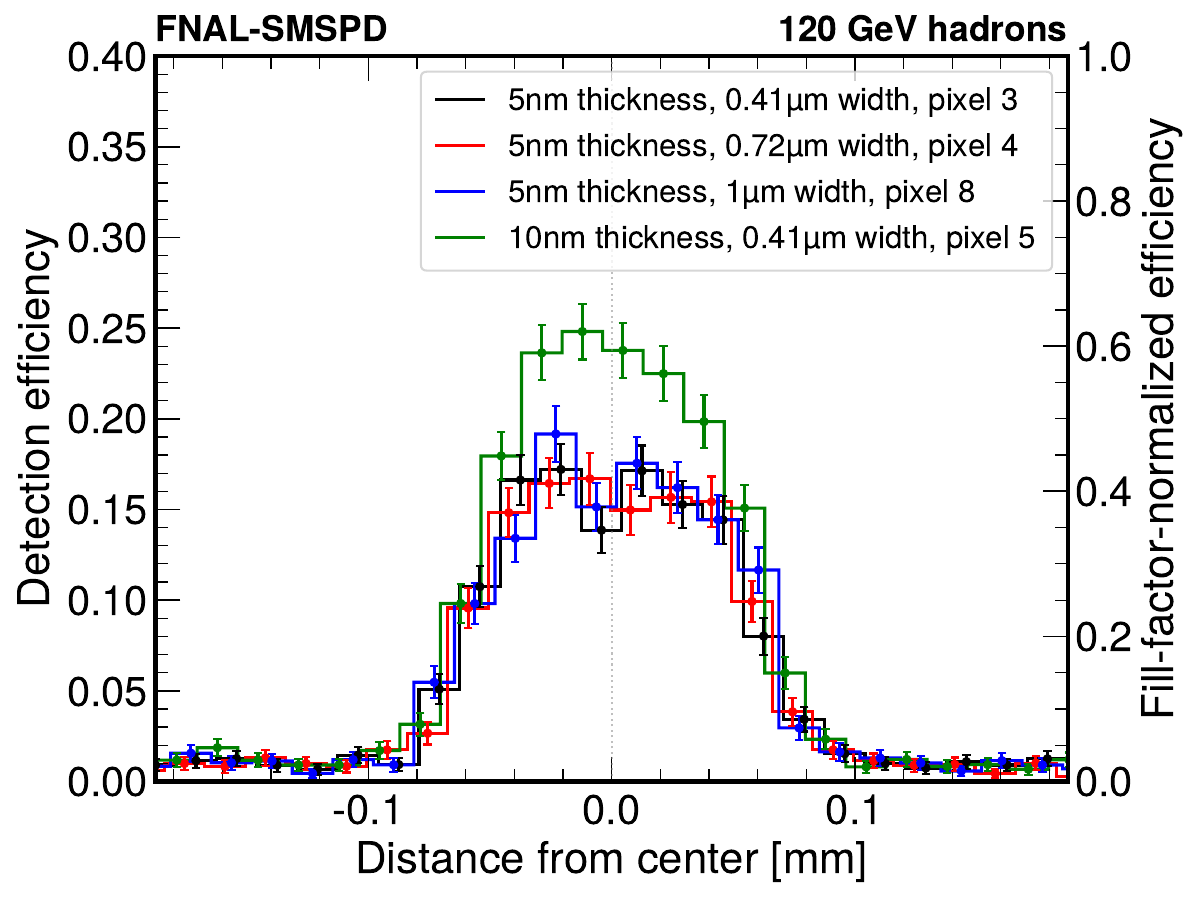}
  \caption{The efficiency along the short axis, orthogonal to the meander direction, of the selected sensors. The bias current supplied to each pixel is presented in Table~\ref{tab:SMSPDCurrents}. 
  The origin corresponds to the fiducial center of a selected pixel. We observe the highest detection efficiency in the sensor with 10~nm-thick microwires. The three 5~nm-thick microwire sensors demonstrate comparable efficiencies at these particular biases with a similar DCR. A more comprehensive comparison across biases is shown in Figure~\ref{fig:biasScan}.
  }
	\label{fig:1DEfficiencyProfile}
\end{figure}

Figure~\ref{fig:1DEfficiencyProfile} shows the (fill-factor-normalized) detection efficiency as a function of the position along the short axis of the pixel. 
For each bin along the short axis, the efficiency is computed by integrating over all events within $\pm$0.25~mm of the pixel center along the long axis.
The integration area is smaller than the full 1~mm length to mitigate the impact of spatial resolution of the reconstructed tracks at the edges of the sensor.

We measure the inclusive detection efficiency by averaging the efficiency over a $500\times 60~\mu \mathrm{m}^2$ fiducial region around the center of the pixel. The selected region is smaller than the active area of the SMSPD to remove the impact of the tracking telescope spatial resolution on the efficiency measurement. At the bias settings used for Figures~\ref{fig:2DEfficiencyMaps} and~\ref{fig:1DEfficiencyProfile}, the sensor with 10~nm-thick microwires achieves the highest detection efficiency, $23.6 \pm 0.8\%$ ($59.1 \pm 2.1\%$ fill-factor-normalized). For all pixels with a 5~nm-thick microwires, efficiencies in the range of $15.1\pm0.7\%$ to $19.5\pm0.8\%$ ($37.8\pm1.8\%$ to $48.8\pm2.0\%$ fill-factor-normalized) are measured.

\begin{figure}[htbp]
    \centering

    \begin{subfigure}[h]{0.49\textwidth}
        \centering
        \includegraphics[width=\textwidth]{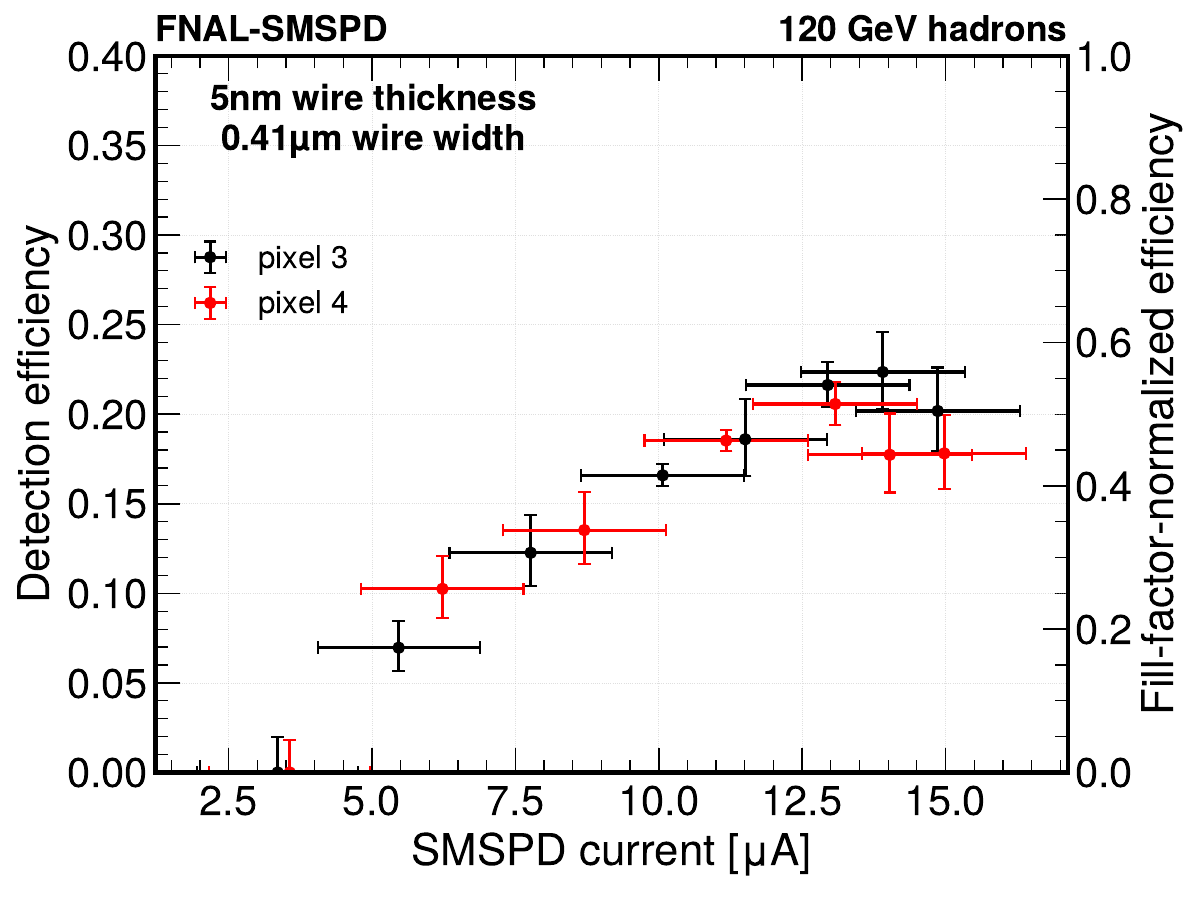}
        \label{fig:biasScan5nm0.41um}
    \end{subfigure}
    \begin{subfigure}[h]{0.49\textwidth}
        \centering
        \includegraphics[width=\textwidth]{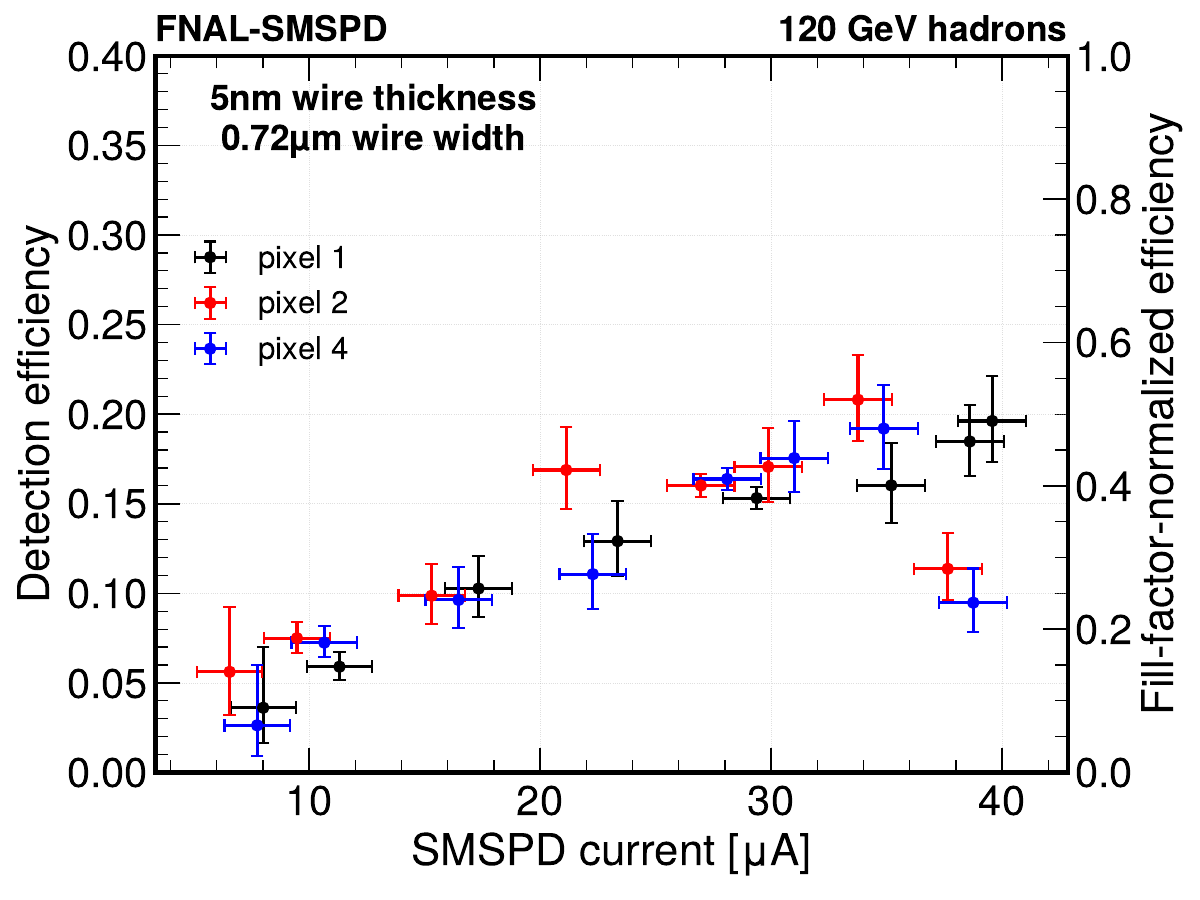}
        \label{fig:biasScan5nm0.72um}
    \end{subfigure}

    \begin{subfigure}[h]{0.49\textwidth}
        \centering
        \includegraphics[width=\textwidth]{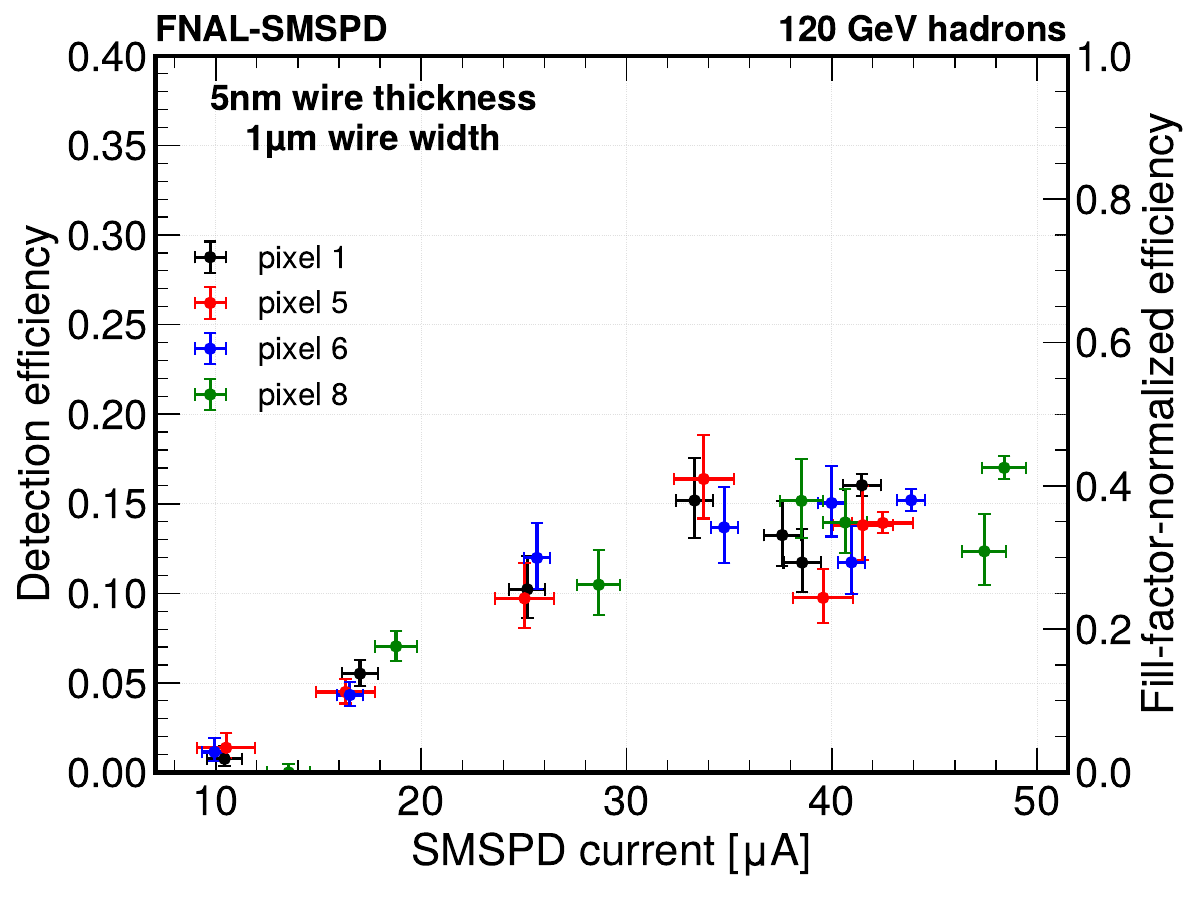}
        \label{fig:biasScan5nm1um}
    \end{subfigure}
    \hfill
    \begin{subfigure}[h]{0.49\textwidth}
        \centering
        \includegraphics[width=\textwidth]{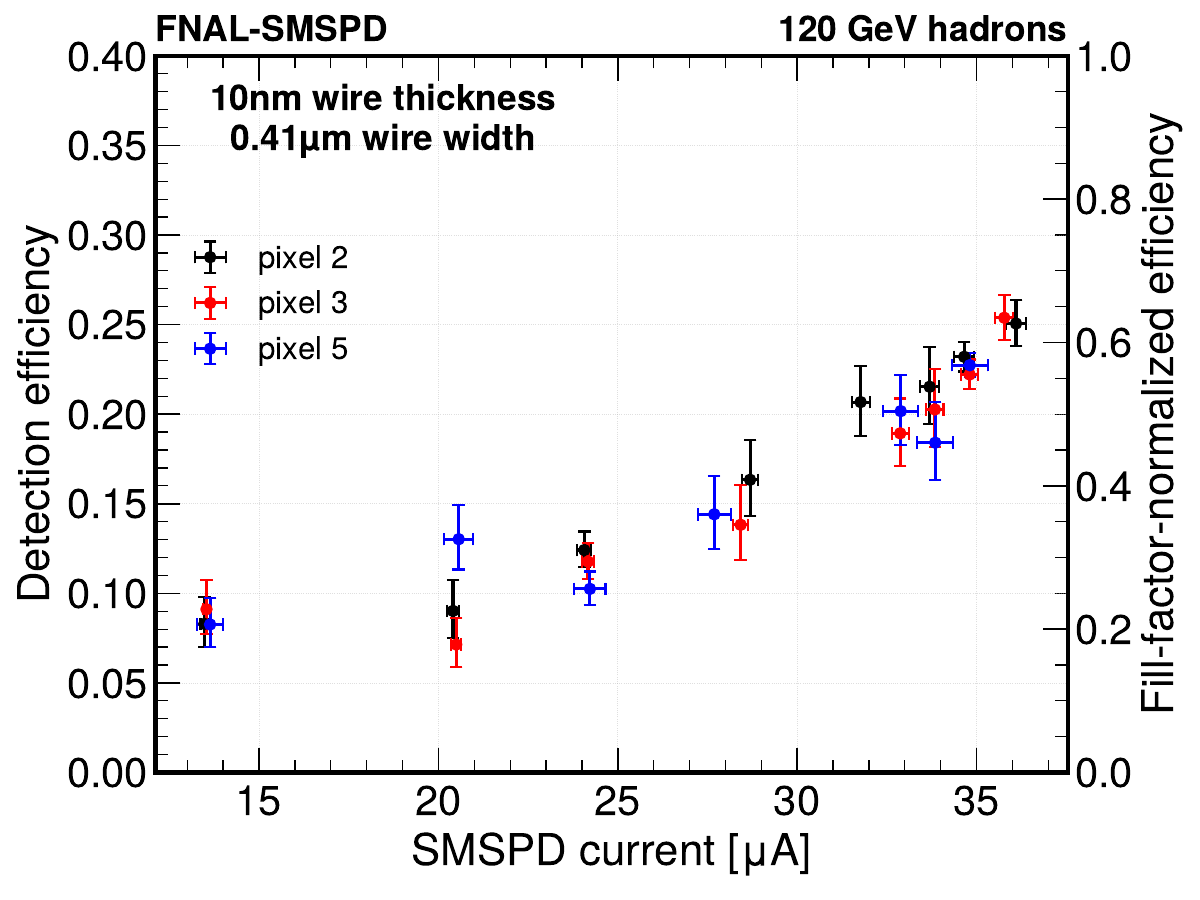}
        \label{fig:biasScan10nm0.72um}
    \end{subfigure}

    \caption{The (fill-factor-normalized) detection efficiency of all four measured SMSPDs (top left: 5~nm-thick, 0.41~\um-wide wires; top right: 5~nm-thick, 0.72~\um-wide wires; bottom left: 5~nm-thick, 1~\um-wide wires; bottom right: 10~nm-thick, 0.41~\um-wide wires) with the associated statistical uncertainty as the vertical error bars. 
    The horizontal error bars correspond to the uncertainty on the SMSPD bias current are from variations of the DC offset in the DC-coupled cryogenic amplifier and the parasitic resistance of the SMSPD across different cool down cycles.     
    }
    \label{fig:biasScan}
\end{figure}

\begin{figure}[htbp]
    \centering

    \begin{subfigure}[h]{0.49\textwidth}
        \centering
        \includegraphics[width=\textwidth]{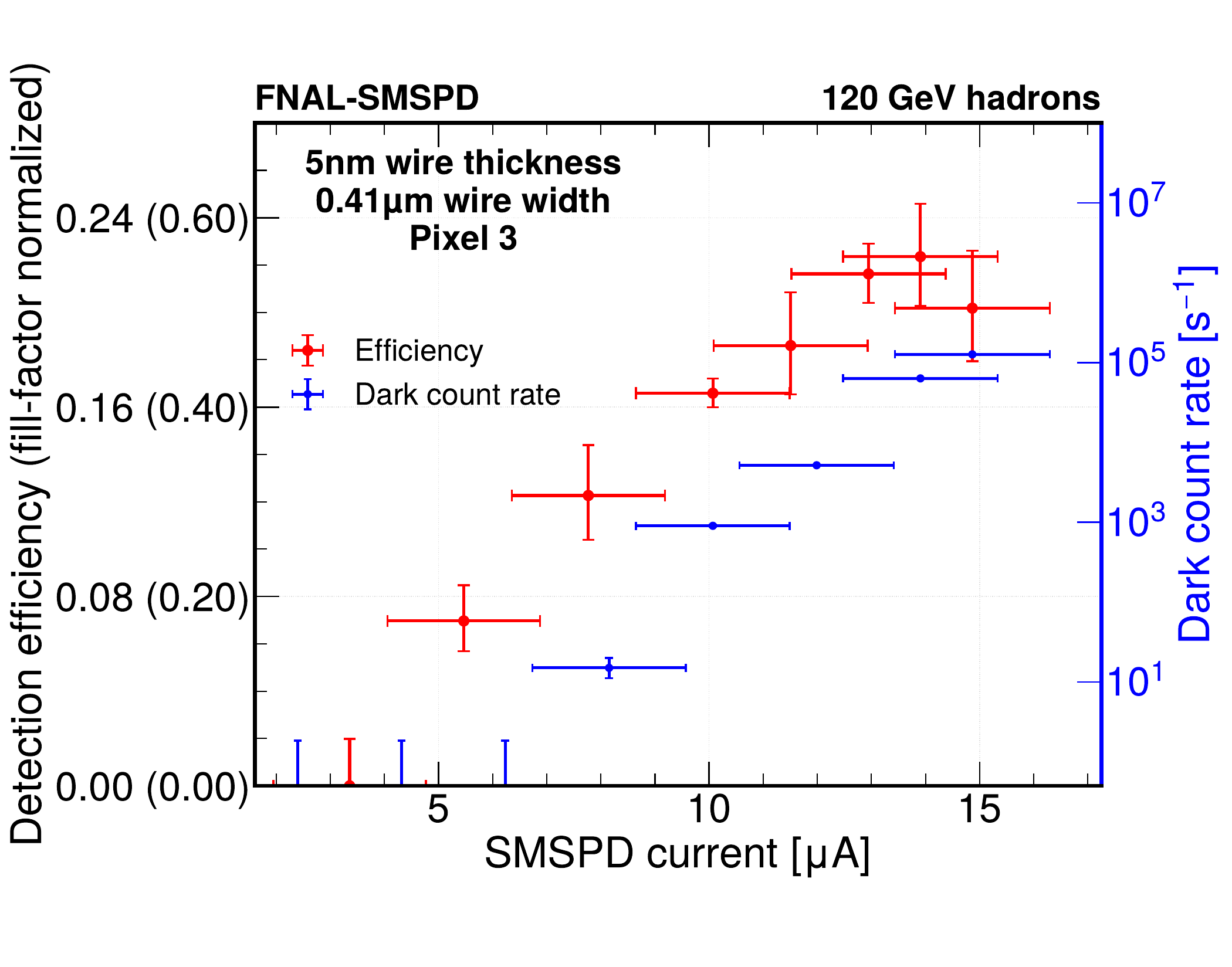}
        \label{fig:subplot1}
    \end{subfigure}
    \hfill
    \begin{subfigure}[h]{0.49\textwidth}
        \centering
        \includegraphics[width=\textwidth]{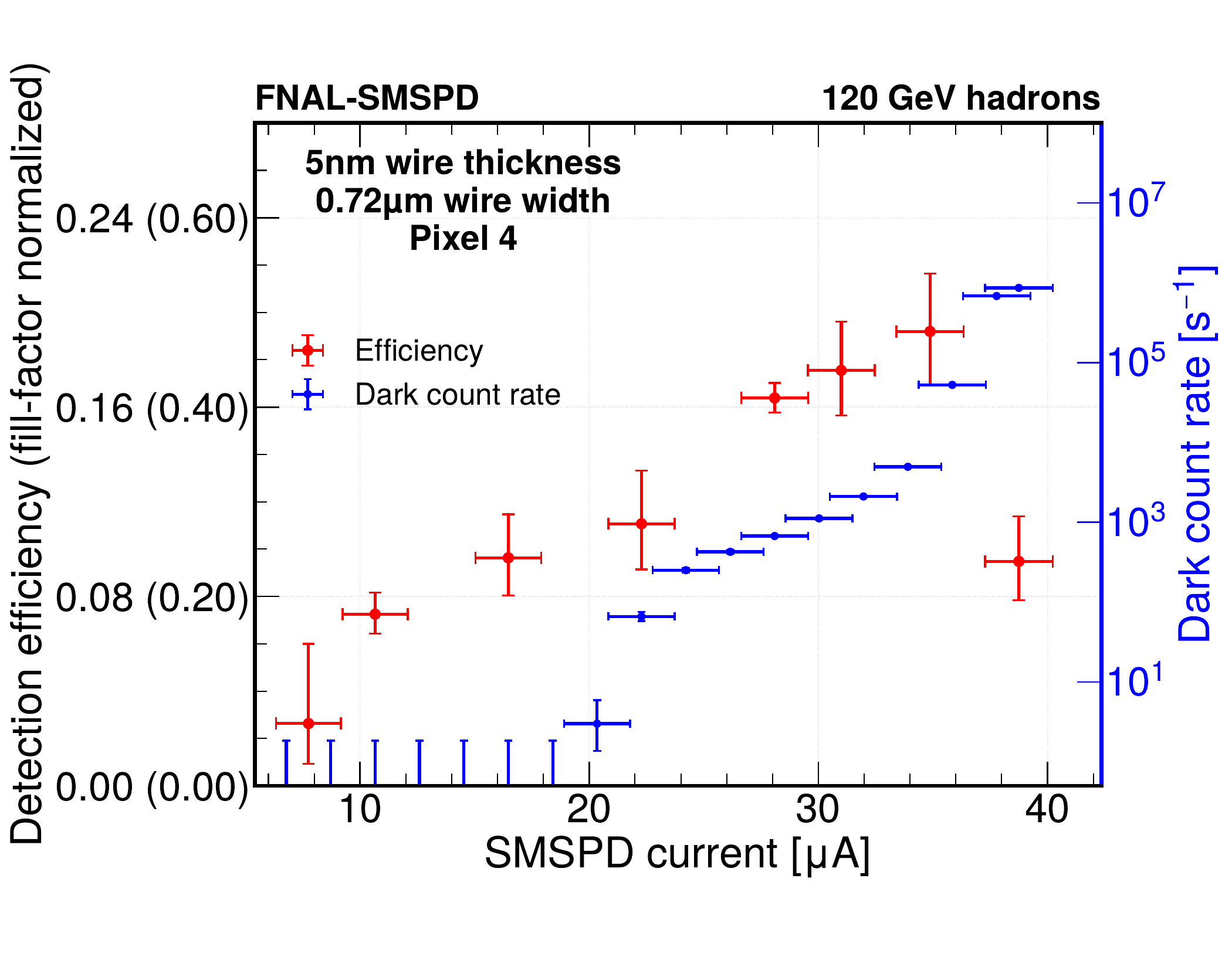}
        \label{fig:subplot2}
    \end{subfigure}


    \begin{subfigure}[h]{0.49\textwidth}
        \centering
        \includegraphics[width=\textwidth]{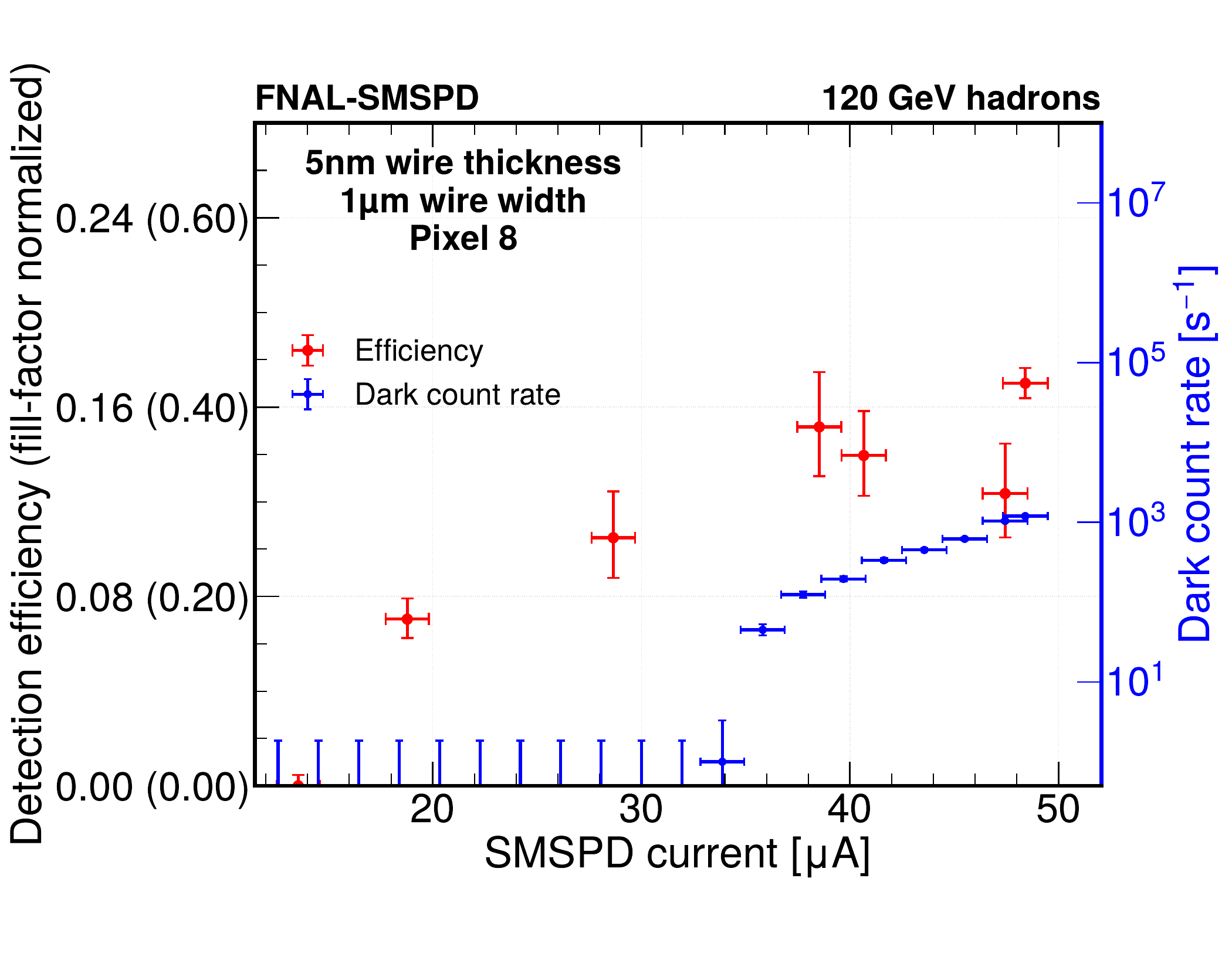}
        \label{fig:subplot3}
    \end{subfigure}
    \hfill
    \begin{subfigure}[h]{0.49\textwidth}
        \centering
        \includegraphics[width=\textwidth]{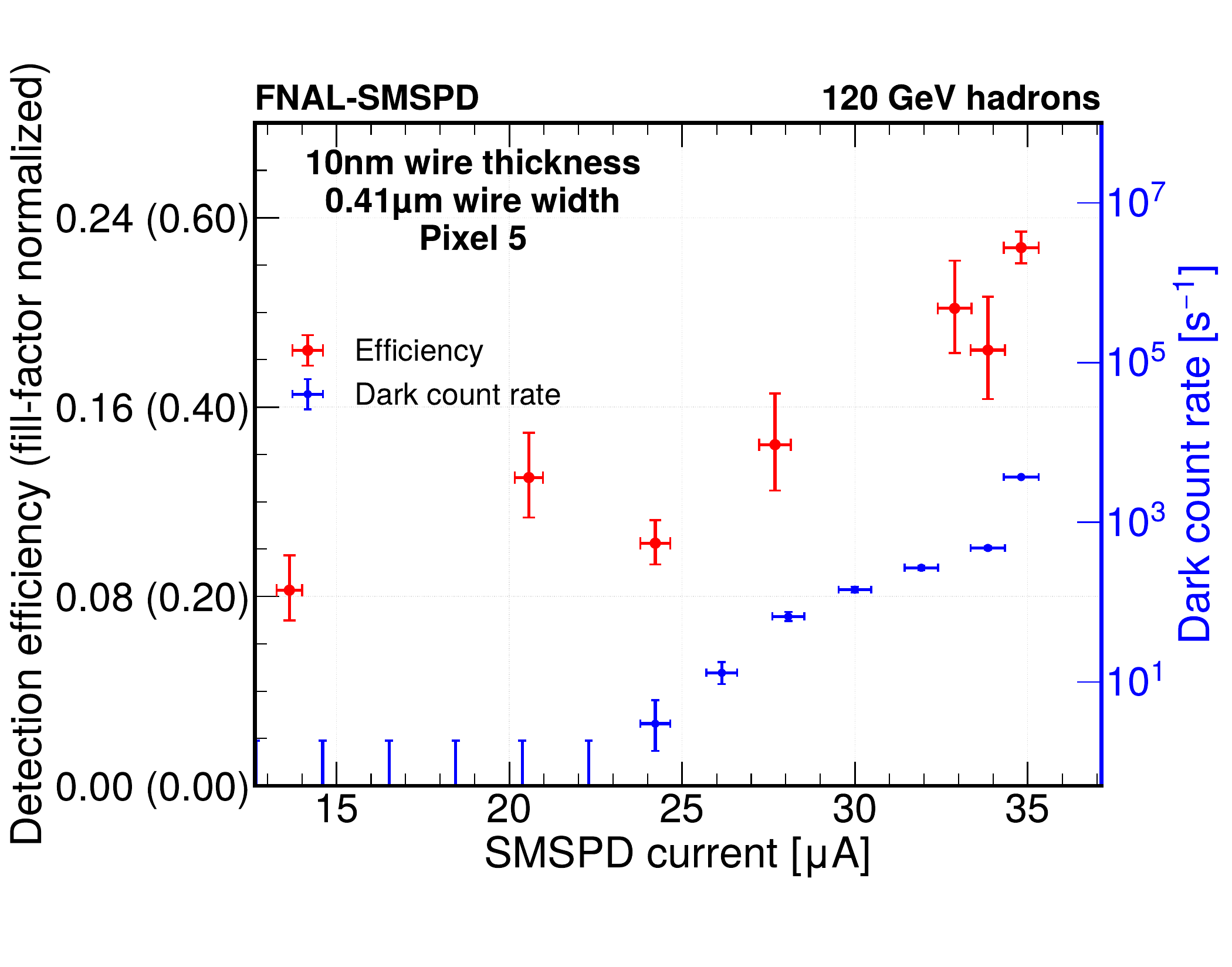}
        \label{fig:subplot4}
    \end{subfigure}

    \caption{The detection efficiency and DCR as a function of bias current for a selected pixel from each sensor. 
    The left axis shows the detection efficiency, with the fill-factor-normalized efficiency given in parentheses.
    The pixel from the 5~nm-thick, 0.41~\um-wide wire sensor is in the top left, the 5~nm-thick, 0.72~\um-wide wire pixel is in the top right, the 5~nm-thick, 1~\um-wide wire pixel is in the bottom left, and the 10~nm-thick, 0.41~\um-wide wire pixel is in the bottom right. 
    The contribution of dark counts to the detection efficiency measurement is negligible, as the independent trigger, together with the hadron impact position and timing requirements, strongly suppresses accidental coincidences.
    Vertical error bars on the dark count rate correspond to statistical uncertainties, which is computed with the Garwood method~\cite{10.1093/biomet/28.3-4.437} using a 68\% confidence interval which provides coverage for event counts following Poisson distributions. 
    If zero dark counts are measured for a sensor at a particular bias, only the vertical error bar is shown.}
    \label{fig:darkCount}
\end{figure}

Figure~\ref{fig:biasScan} shows the inclusive efficiency with respect to the SMSPD bias current. 
The detection efficiency of one pixel per SMSPD is overlaid with its DCR, as shown in Figure~\ref{fig:darkCount}.
The DCR was measured in situ with a Swabian Time Tagger immediately before the beam was turned on.

For the sensors with 5~nm-thick microwires, the detection efficiency plateaus with respect to the SMSPD bias current, consistent with a saturated internal detection efficiency~\cite{saturatedPCR, SaturatedPCR2}.
The maximum detection efficiencies are $21.5\pm1.2\%$ ($53.7\pm3.1\%$ fill-factor-normalized), $19.9\pm1.4\%$ ($49.7\pm3.4\%$), and $16.2\pm0.6\%$ ($40.4\pm1.6\%$) for wire widths of 0.41, 0.72, and 1~$\mu$m, respectively.
The plateau efficiency increases as the wire width decreases, which we attribute to the lower energy threshold for hotspot formation in narrower microwires.
In contrast, the sensor with 10~nm-thick microwires reaches a higher maximum detection efficiency of $24.4\pm0.6\%$ ($61.0\pm1.6\%$ fill-factor-normalized), but shows no plateau.

One possible interpretation, assuming the detected signal arises predominantly from energy deposited directly in the microwire rather than from energy transferred from the substrate, is that the 10~nm-thick film has a higher energy threshold for hotspot formation that exceeds the typical deposited energy from 120~GeV hadrons, preventing the efficiency from saturating. 
Within the same picture, the higher efficiency of the thicker film would reflect the higher probability of an energy deposit in the microwire, owing to the longer path length of the hadron through the film.
This interpretation suggests that combining thicker films, to increase the probability of energy deposition, with narrower microwires, to lower the energy threshold, is a promising path toward SMSPDs with high efficiency for charged-particle detection, which we plan to explore in future studies.

\FloatBarrier
\section{Summary}
\label{sec:summary}

In summary, this paper presents detailed studies of four 8-channel $1\times1$~mm$^{2}$ WSi SMSPD arrays exposed to a 120~GeV hadron beam at the CERN SPS H6 beam line.
The absolute and calibrated detection efficiency was measured for 120~GeV hadrons and compared across wire geometries, enabled by the pixel tracker that provided precise spatial resolution of 12.3~\um. 
For the 5~nm-thick sensors, the efficiency plateaus with bias current, consistent with a saturated internal detection efficiency.
The maximum efficiency increases from $16.2\pm0.6\%$ to $21.5\pm1.2\%$ ($40.4\pm1.6\%$ to $53.7\pm3.1\%$ fill-factor-normalized) as the wire width decreases from 1 to 0.41~\um, consistent with narrower microwires having lower energy threshold.
The sensor with 10~nm-thick microwires reaches the highest efficiency, $24.4\pm0.6\%$ ($61.0\pm1.6\%$ fill-factor-normalized), but shows no plateau.
These observations may indicate that increasing the film thickness enhances the interaction probability at the cost of a higher effective energy threshold for detection, which could motivate future devices combining thicker films with narrower microwires.
These results represent an important step toward high-efficiency superconducting microwire detectors for particle detection and identification at next-generation accelerator-based experiments such as the FCC-ee and Muon Collider.

\FloatBarrier

\acknowledgments
This manuscript has been authored by FermiForward Discovery Group, LLC under Contract No. 89243024CSC000002 with the U.S. Department of Energy, Office of Science, Office of High Energy Physics.
This work was partially supported by the Fermilab Laboratory Directed Research and Development (LDRD) program and New Initiatives Program. 
The University of Geneva acknowledges support from the SERI CHEF program (Swiss High Energy Physics for the FCC).
Part of this research was performed at the Jet Propulsion Laboratory, California Institute of Technology, under contract with the National Aeronautics and Space Administration.
We thank CERN for providing the test beam for the excellent performance of the accelerator and support of the test beam facility, in particular M. Doser, M. Jaekel, L. Zwalinski, and L. J. Nevay.

\bibliography{refs}
\bibliographystyle{jhep}
\end{document}